\documentclass[12pt,a4paper]{article}
\pdfoutput=1
\usepackage[utf8]{inputenc}
\usepackage{a4wide}
\usepackage{amsmath}
\usepackage{amssymb}
\usepackage{amsfonts}
\usepackage{cite}
\usepackage[table]{xcolor}
\usepackage{arydshln}
\usepackage{adjustbox}
\usepackage{multirow}
\usepackage{pdflscape}
\usepackage{textcomp}
\usepackage{gensymb}
\usepackage{graphicx}
\graphicspath{{./figs}}
\usepackage{diagbox}
\usepackage{pifont}
\usepackage{bigstrut}
\usepackage[small,bf]{caption}
\usepackage{tabulary}
\usepackage{booktabs}
\usepackage{stackengine}
\usepackage{mathtools}
\usepackage{enumerate}
\usepackage[bb=boondox]{mathalfa}
\usepackage[linktocpage=true]{hyperref}
\usepackage{mathrsfs}
\newcommand{\bp}{\bar{M}_\mathrm{Pl}}
\newcommand{\bj}{\bar{j}}

\newcommand{\btau}{\bar{\tau}}
\newcommand{\bS}{\bar{S}}

\DeclareMathOperator{\im}{Im}
\DeclareMathOperator{\re}{Re}

\DeclarePairedDelimiter{\abs}{\lvert}{\rvert}

\newcommand{\mS}{\mathsf{S}}
\newcommand{\mT}{\mathsf{T}}
\definecolor{darkgreen}{rgb}{0.0, 0.5, 0.0}
\numberwithin{equation}{section}
\makeatletter
\g@addto@macro\bfseries{\boldmath}
\let\oldabs\abs
\def\abs{\@ifstar{\oldabs}{\oldabs*}}
\makeatother

\begin{document}

\begin{center}
{\bf\Large A closer look at modular domain walls \\[2mm]
and their cosmological implications}\\[8mm]
Arsenii~Titov\,\footnote{E-mail: \href{mailto:arsenii.titov@unipd.it}{\texttt{arsenii.titov@unipd.it}}}
and
Xin~Wang\,\footnote{E-mail: \href{mailto:xin.wang@unipd.it}{\texttt{xin.wang@unipd.it}}}
\\[8mm]
\textit{Dipartimento di Fisica e Astronomia ``Galileo~Galilei'', \\
Università degli Studi di Padova,  
Via Francesco~Marzolo 8, 35131 Padova, Italy} \\[2mm]
\textit{INFN, Sezione di Padova,  
Via Francesco~Marzolo 8, 35131 Padova, Italy}
\end{center}
\vspace{8mm}

\begin{abstract}
\noindent 
Modular-invariant scalar potentials generally have several degenerate vacua, including the fixed points $\tau=i$ and $\tau=\omega=e^{2\pi i/3}$. 
Domain walls separating these vacua naturally form in the early universe. 
We study such domain wall solutions in global supersymmetry and in supergravity. 
We distinguish the walls separating vacua inside a single fundamental domain 
of the modular group from those between vacua related by modular transformations.
A dilaton contribution acts as a bias that drives otherwise stable walls to annihilate or recombine into composite walls. This produces a stochastic gravitational-wave background with a peak frequency controlled by the scale of gaugino condensation.
We also discuss the possibility of primordial black hole formation
through the evolution of closed modular domain walls in supergravity.
\end{abstract}
\setcounter{footnote}{0}
\vspace{8mm}

\clearpage
\tableofcontents

\section{Introduction}
\label{sec:intro}
%
Modular invariance inherent to toroidal and orbifold string theory compactifications~\cite{Hamidi:1986vh,Dixon:1986qv,Lauer:1989ax,Lauer:1990tm} 
can be consistently implemented in four-dimensional supersymmetric field theories~\cite{Ferrara:1989bc,Ferrara:1989qb}. 
In 2017, Ref.~\cite{Feruglio:2017spp} showed that modular invariance 
can play the role of a flavour symmetry, with the modulus $\tau$ 
being the only field responsible for flavour symmetry breaking. 
This proposal led to a renewed interest in modular-invariant effective theories 
over the last decade, resulting in predictive lepton flavour models, 
see Refs.~\cite{Kobayashi:2018vbk,Kobayashi:2018rad,Penedo:2018nmg,Criado:2018thu,Kobayashi:2018scp,Novichkov:2018ovf,Novichkov:2018nkm} for early works and Refs.~\cite{Feruglio:2019ybq,Kobayashi:2023zzc,Ding:2023htn} for reviews.
 
Combining modular invariance with a CP symmetry leads to an even more constrained framework, in which the only source of both 
flavour symmetry breaking and spontaneous CP violation 
is the vacuum expectation value (VEV) of the modulus $\tau$~\cite{Novichkov:2019sqv} 
(see also~\cite{Kobayashi:2019uyt}).
In fact, such a unification of modular and CP symmetries is expected in string theory~\cite{Baur:2019kwi,Baur:2019iai}.
It has later been shown that modular and CP-invariant theories 
also provide an alternative solution to the strong CP problem~\cite{Feruglio:2023uof}. 
The proposed mechanism based on the full modular group SL$(2,Z)$ 
has been further studied in detail~\cite{Feruglio:2024ytl,Feruglio:2025ajb} 
and extended to both infinite subgroups of SL$(2,Z)$~\cite{Feruglio:2024ytl} 
and finite modular groups~\cite{Petcov:2024vph,Penedo:2024gtb,Feruglio:2024ytl,Liu:2026ati}.

While most bottom-up studies treat the VEV of $\tau$ as a free parameter, 
fixing its value by optimising agreement with flavour data, in a complete model 
the modulus VEV should follow from a modular-invariant potential. 
This is the formidable problem of moduli stabilisation, see, e.g., Ref.~\cite{McAllister:2023vgy} for a recent review.
In the context of supergravity, modular-invariant potentials 
motivated by non-perturbative gaugino condensation in heterotic string theory~\cite{Ferrara:1982qs,Derendinger:1985kk,Dine:1985rz}
were studied long ago in~\cite{Font:1990nt,Ferrara:1990ei,Cvetic:1991qm}. 
This class of potentials has been recently revisited in~\cite{Novichkov:2022wvg,Leedom:2022zdm,King:2023snq}.%
\footnote{Very recently, Ref.~\cite{Hernandez-Segura:2026oyy} performed an analysis of the stabilisation of the three moduli associated with the Siegel modular group Sp$(4,Z)$, generalising the case of one modulus associated with SL$(2,Z)$.} 
In particular, Ref.~\cite{Novichkov:2022wvg} has found new global minima allowing for spontaneous CP violation. 
Interestingly, some of these potentials may realise slow-roll inflation~\cite{Ding:2024neh,King:2024ssx,Ding:2024euc}.%
\footnote{Another class of modular-invariant scalar potentials 
suitable for inflation 
has been proposed in~\cite{Kallosh:2024ymt,Kallosh:2024pat,Kallosh:2024kgt}.}

Generally, the supergravity-motivated modular-invariant scalar potentials 
have multiple degenerate minima, including the fixed points $\tau=i$ and $\tau=\omega=e^{2\pi i/3}$. Domain walls separating these vacua naturally form 
in the early universe~\cite{Cvetic:1991vp,Cvetic:1992bf,Cvetic:1992cv}. 
Collapse of domain walls through a potential bias term 
generates gravitational waves (GWs), see Refs.~\cite{Saikawa:2017hiv,Roshan:2024qnv} for reviews. 
In the context of modular domain walls, such a possibility has been recently investigated in~\cite{King:2024lki}.

In this work, we
take a closer look at the modular-invariant scalar potentials for
the modulus $\tau$ motivated by gaugino condensation.
We classify their vacuum structure and study domain walls connecting these vacua in both global supersymmetry (SUSY) and supergravity. We distinguish between domain walls connecting modular-inequivalent vacua within a single fundamental domain and those connecting modular images of a vacuum in different fundamental domains. For walls between modular images, we determine the conditions for elementary Bogomol'nyi--Prasad--Sommerfield (BPS) walls to exist in global SUSY. For walls within a single fundamental domain, we numerically compute the wall profiles, and investigate how they are modified by a potential bias arising from the dilaton sector. Interestingly, in a three-vacuum case, the bias term uplifts the intermediate vacuum while leaving the two outer vacua degenerate, allowing composite walls, including solutions with a de Sitter (dS) world-volume in supergravity. We then explore the cosmological implications of this three-vacuum scenario, considering GWs from two-stage wall annihilation in global SUSY and primordial black hole (PBH) formation through the development of a wormhole throat during the evolution of closed walls in supergravity.

The remainder of this paper is organised as follows. In section~\ref{sec:potential}, we review the modular-invariant scalar potentials and classify their vacuum structure. In section~\ref{sec:DWs}, we study domain wall solutions in both global SUSY and supergravity. In section~\ref{sec:cosmo}, we discuss their cosmological implications, including GWs and PBHs. We conclude in section~\ref{sec:conclusions}. Appendix~\ref{app:2D} provides further details on the shape of the modular-invariant potentials, while appendix~\ref{app:pbh-evolution} describes the numerical implementation of PBH evolution.

\section{Modular-invariant scalar potentials}
\label{sec:potential}
%
%
\subsection{Single modulus case}
\label{sec:Vtau}
%
We consider the familiar Kähler potential and the superpotential:
\begin{align}
 K(\tau,\btau) &= - 3 \Lambda_K^2 \ln \left(-i\tau + i\btau\right)\,, 
 \label{eq:K}\\
 W(\tau) &= \Lambda_W^3 \frac{\mathcal{H}(\tau)}{\eta(\tau)^{2 k_W}} 
 \qquad \text{with} \qquad k_W = 3 \frac{\Lambda_K^2}{\bp^2}\,, 
 \label{eq:W}
\end{align}
with $\bp = 2.43 \times 10^{18}$~GeV being the reduced Planck mass. 
We keep the scales $\Lambda_K$ and $\Lambda_W$ as free parameters. 
In supergravity $\Lambda_K = \bp$, $k_W = 3$, i.e., 
the superpotential transforms with the modular weight $-3$. 
The function $\mathcal{H}(\tau)$ is a dimensionless modular function of weight zero, 
which has no singularities in the fundamental domain. 
Its most general form is
\begin{equation}
 \mathcal{H}(\tau) = (J(\tau)-1)^{m/2} J(\tau)^{n/3} P(J(\tau))\,,
 \label{eq:H}
\end{equation}
with $J(\tau) \equiv j(\tau)/1728$ and $j(\tau)$ being Klein's $j$-invariant, 
$P(J(\tau))$ a polynomial in $J(\tau)$, 
and $m,n$ non-negative integers~\cite{Rademacher:1938}.%
\footnote{For future convenience, we normalise 
$H(\tau)$ usually defined as $H(\tau) =  (j(\tau)-1728)^{m/2} j(\tau)^{n/3} P(j(\tau))$ by $1728^{m/2+n/3}$, 
and rename the arbitrary polynomial $P(j(\tau)) = P(1728 J(\tau))$ simply as $P(J(\tau))$.}

Strictly speaking, despite the zero weight, $\mathcal{H}(\tau)$ is modular-invariant only up to a multiplier system, 
i.e., a $\tau$-independent phase, unless $m$ is even and $n$ is a multiple of~3. This follows 
from the fractional powers in eq.~\eqref{eq:H}, which are defined through the 
holomorphic Eisenstein series $E_4(\tau)$ and $E_6(\tau)$ of weights 4 and 6, respectively: 
\begin{equation}
 J(\tau)^{1/3} = \frac{E_4(\tau)}{12\,\eta(\tau)^8}
 \qquad \text{and} \qquad 
 (J(\tau)-1)^{1/2} = \frac{E_6(\tau)}{12^{3/2}\,\eta(\tau)^{12}}\,,
\end{equation}
so that
\begin{equation}
 \mathcal{H}(\tau) = \frac{E_6(\tau)^m\,E_4(\tau)^n\,P(J(\tau))}{12^{3m/2+n}\,\eta(\tau)^{12m+8n}}\,.
 \label{eq:HEis}
\end{equation}
The modular weight of $\mathcal{H}$ vanishes for any $(m,n)$, since $6m+4n-(12m+8n)/2=0$, 
but the factor $\eta^{-(12m+8n)}$ carries the multiplier system of the Dedekind eta 
function, $v_\eta^{-(12m+8n)}$.  
On the generators $\mS$ and $\mT$ of the modular group (with $\mS:\tau\to-1/\tau$ and $\mT:\tau\to\tau+1$), 
$v_\eta(\mS) = e^{-i\pi/4}$ and $v_\eta(\mT) = e^{i\pi/12}$,
implying
\begin{equation}
\mathcal{H}(-1/\tau) = (-1)^m\,\mathcal{H}(\tau)\,, \qquad 
\mathcal{H}(\tau+1) = (-1)^m\,e^{-2\pi i\,n/3}\,\mathcal{H}(\tau)\,.
\label{eq:Hmult}
\end{equation}
The combination of the above two transformations leads to
$\mathcal{H}((\mS\mT)\tau) = e^{-2\pi i\,n/3}\,\mathcal{H}(\tau)$ with $(\mS\mT)\tau = -1/(\tau+1)$. 
The phase is trivial if and only if $12m+8n \equiv 0 \pmod{24}$, in which case $\mathcal{H}$ 
reduces to a polynomial in $J$. For all other values of $(m,n)$ the superpotential 
transforms with an additional constant phase, which can always be compensated by a 
Kähler transformation. Such a phase does not affect the scalar potential, which 
depends on $|\mathcal{H}|^2$ and $|D_\tau W|^2$, nor the vacuum conditions discussed below. 
It does, however, determine whether $W$ takes different values at modular images 
of the same vacuum, and therefore whether domain walls can interpolate between 
them; we will come back to this point in section~\ref{sec:SUSYDWs}.

The scalar potential in $\mathcal{N}=1$ supergravity has the following form (see, e.g.,~\cite{Ibanez:2012zz}):
\begin{equation}
 V = e^{K/\bp^2} \left(K^{i\bj} D_i W D_{\bj} \overline{W} - 3 \frac{\abs{W}^2}{\bp^2}\right)\,,
 \label{eq:V}
\end{equation}
where $D_i \equiv \partial_i + \partial_i K/\bp^2$ with $\partial_i$ being the derivative 
with respect to the corresponding field, and $K^{i\bj}$ the inverse of the 
Kähler metric $K_{i\bj} \equiv \partial_i\partial_{\bj} K$. Bar indices refer to conjugate fields. Applying this formula to our case with $K$ and $W$ given in eqs.~\eqref{eq:K} 
and \eqref{eq:W}, and $i = \tau$, $\bj = \btau$, we find
\begin{equation}
 V(\tau,\btau) = \frac{\Lambda_V^4}{(2\im\tau)^{k_W} \abs{\eta(\tau)}^{4k_W}} 
 \left[\abs{i \mathcal{H}'(\tau) + \frac{k_W}{2\pi} \mathcal{H}(\tau) \hat{G}_2(\tau,\btau)}^2 \frac{(2\im\tau)^2}{3} - k_W \abs{\mathcal{H}(\tau)}^2\right]\,,
 \label{eq:sugra-potential}
\end{equation}
where we have introduced $\Lambda_V^4 \equiv
\Lambda_W^6/\Lambda_K^2$ 
as the mass scale of the scalar potential. 
$\mathcal{H}'(\tau)$ denotes the derivative of $\mathcal{H}$ with respect to $\tau$.
$\hat{G}_2(\tau,\btau)$ is the non-holomorphic Eisenstein function of weight 2. 
The vacuum structure of this potential for various choices of $\mathcal{H}(\tau)$ 
was analysed long ago in~\cite{Cvetic:1991qm} 
and more recently revisited in~\cite{Novichkov:2022wvg,Leedom:2022zdm,King:2023snq}.

In the global SUSY limit, one has $\bp \to \infty$ and $k_W \to 0$. 
In this limit, the scalar potential reduces to
\begin{equation}
 V(\tau,\btau) = \frac{4\Lambda_W^6}{3\Lambda_K^2} \left(\im\tau\right)^2 \abs{\mathcal{H}'(\tau)}^2\,.
 \label{eq:VSUSY}
\end{equation}
Of course, the same result follows from the formula 
for the scalar potential in the global SUSY setting, which reads
$V = K^{i\bj}\partial_iW\partial_{\bj}\overline{W}$.
Global minima of this potential with $V=0$ correspond to the zeroes of $\mathcal{H}'$, 
which has the following structure:
\begin{equation}
 \mathcal{H}'(\tau) = (J(\tau)-1)^{m/2} J(\tau)^{n/3}  J'(\tau) \left[\left(
 \frac{m}{2}\frac{1}{J(\tau)-1} 
 +\frac{n}{3} \frac{1}{J(\tau)}\right) P(J(\tau)) 
 + \frac{dP(J)}{dJ}\right]\,.
\end{equation}
In the following, we restrict our analysis to $P(J(\tau))=1$, so that
the above expression simplifies to
\begin{equation}
 \mathcal{H}'(\tau) = (J(\tau)-1)^{m/2} J(\tau)^{n/3}  J'(\tau) 
 \left[\frac{m}{2}\frac{1}{J(\tau)-1} 
 +\frac{n}{3} \frac{1}{J(\tau)}\right]\,.
 \label{eq:H'}
\end{equation}
Below we consider different values of $(m,n)$.
\begin{enumerate}
 \item $(0,0)$: $\mathcal{H} = 1$ and the potential $V = 0$;
 \item $(0,1)$: single minimum at $\tau = i$;
 \item $(1,0)$: single minimum at $\tau = \omega$;
 \item $(1,1)$: single minimum at $\tau = \tau_0^{(1,1)} \approx -0.240+0.971 i$, which lies on the lower boundary of the fundamental domain (the unit arc) and corresponds to the zero of the square bracket in eq.~\eqref{eq:H'};
 \item $(0,n)$ with $n\geq2$: two minima at $\tau = i$ and $\tau = \omega$;
 \item $(m,0)$ with $m\geq2$: two minima at $\tau = i$ and $\tau = \omega$;
 \item $(1,n)$ with $n\geq2$: two minima at $\tau = \omega$ and $\tau = \tau_0^{(1,n)}$, with $\tau_0^{(1,n)}$ being a point on the unit arc corresponding to the zero of the square bracket;
 \item $(m,1)$ with $m\geq2$: two minima at $\tau = i$ and $\tau = \tau_0^{(m,1)}$;
 \item $(m,n)$ with $m\geq2$ and $n\geq2$: three minima at $\tau=i$, $\tau=\omega$ and $\tau=\tau_0^{(m,n)}$.%
 \footnote{At $\tau=\tau_0^{(m,n)}$, the function $J(\tau)$ has rational values: $J(\tau_0^{(m,n)})=2n/(3m+2n)$.}
\end{enumerate}

Since all minima of the potential lie on the unit arc,
parameterised by $\tau = e^{i\theta}$ with $\pi/2 \leq \theta \leq 2\pi/3$, it proves convenient 
to introduce the canonically normalised field
\begin{equation}
 \varphi = \sqrt\frac{3}{2} \Lambda_K \ln\tan\frac{\theta}{2}\,,
 \label{eq:phican}
\end{equation}
with the fixed points $\tau=i$ and $\tau=\omega$ corresponding to
\begin{align}
 \tau &= i  & \Leftrightarrow && \theta&=\frac{\pi}{2} &\Leftrightarrow &&  \varphi &= 0\,, \\
 \tau &= \omega & \Leftrightarrow && \theta&=\frac{2\pi}{3} & \Leftrightarrow &&  \varphi &= \frac{\sqrt3\ln3}{2\sqrt2} \Lambda_K \approx 0.673\, \Lambda_K\,.
\end{align}
The kinetic term for this real scalar field is indeed canonically normalised:
\begin{equation}
 \mathcal{L}_\mathrm{kin} = K_{\tau\btau} \partial_\mu\tau \partial^\mu\btau 
 = \frac{3\Lambda_K^2}{4} \frac{\partial_\mu\theta \partial^\mu\theta}{\sin^2\theta}
 = \frac{1}{2} \partial_\mu\varphi \partial^\mu\varphi\,.
\end{equation}

\begin{figure}[t!]
\centering
\includegraphics[width=\textwidth]{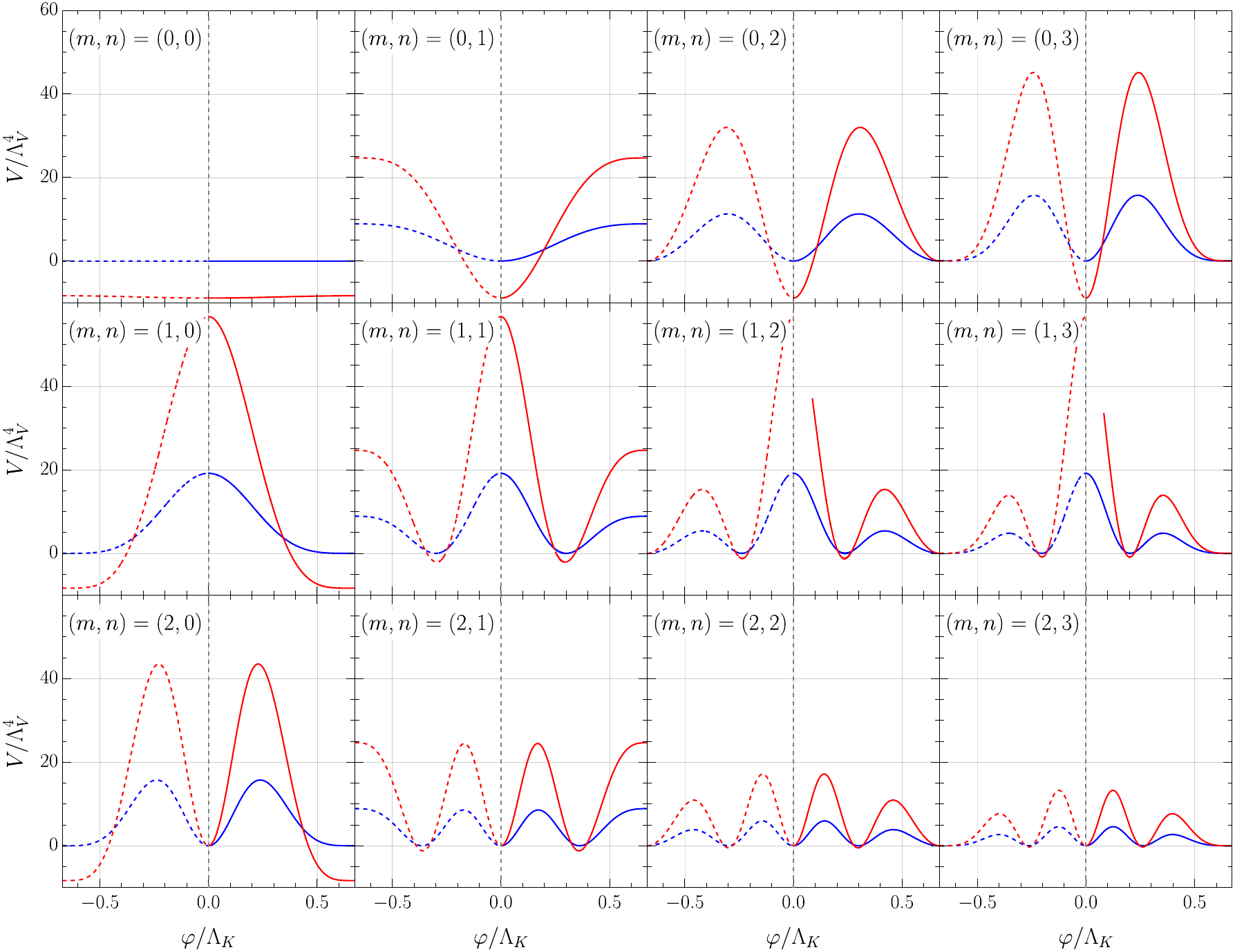}
\caption{Scalar potential $V(\varphi)$ in the global SUSY framework (\textit{blue}) and in supergravity (\textit{red})  normalised to
$\Lambda_V^4$
along the unit arc 
$\tau = e^{i\theta}$, with $\theta = 2\arctan\exp(\sqrt{2/3}\,\varphi/\Lambda_K)$.
The \textit{solid lines} correspond to $\pi/2 \leq \theta \leq 2\pi/3$, while the \textit{dashed lines} 
to $\pi/3 \leq \theta \leq \pi/2$, i.e., the values that can be obtained 
from $\pi/2 \leq \theta \leq 2\pi/3$
by either $\mS$ or CP transformation. 
The vertical \textit{grey dashed line} at $\varphi=0$ corresponds to $\theta=\pi/2$, i.e., $\tau=i$.
See text for further details.}
\label{fig:potential}
\end{figure}

Under $\mS$, $\tau \xrightarrow{\mS} -1/\tau$, and under CP, $\tau \xrightarrow{\rm CP} -\overline{\tau}$. For $\tau = e^{i\theta}$, the action of both corresponds to
\begin{equation}
 \theta \to \pi-\theta \qquad \Leftrightarrow \qquad \varphi \to -\varphi\,.
\end{equation}
In a modular and CP-invariant theory, the scalar potential along the unit arc is an even function of $\varphi$, i.e., $V(\varphi) = V(-\varphi)$. 
In Fig.~\ref{fig:potential}, we show its shape for different values of $(m,n)$.
We keep the negative values of $\varphi$ to explicitly show 
the invariance of the potential under $\mS$/CP. 
We do not display the values of $\abs{\varphi}/\Lambda_K \gtrsim 0.673$ corresponding to $\theta < \pi/3$ and $\theta>2\pi/3$. Note that these field values in the moduli space 
can be mapped by a modular transformation 
to the right and left boundaries of the fundamental domain, i.e., 
$\tau = \pm \frac{1}{2} + i y$ with $y>\sqrt3/2$.%
\footnote{It is straightforward to show that 
\begin{align*}
e^{i\theta} &\xrightarrow{\mS\mT^{-1}} \frac{1}{1-e^{i\theta}} = \frac{1}{2}+ i\, y(\theta)
\qquad \text{with} \qquad
y(\theta) =\frac12 \frac{\sin\theta}{1-\cos\theta} > \frac{\sqrt3}2 
\qquad \text{for} \qquad 0<\theta<\pi/3\,, \\
e^{i\theta} &\xrightarrow{\mS\mT} -\frac{1}{1+e^{i\theta}} = -\frac{1}{2}+ i\, y(\theta)
\qquad \text{with} \qquad
y(\theta) =\frac12 \frac{\sin\theta}{1+\cos\theta} > \frac{\sqrt3}2 
\qquad \text{for} \qquad 2\pi/3<\theta<\pi\,,
\end{align*}
where $\mS = \begin{pmatrix}0&1\\-1&0\end{pmatrix}$ and 
$\mT = \begin{pmatrix}1&1\\0&1\end{pmatrix}$ are the generators of the modular group.}

In the cases with either $m \geq 2$ and $n < 2$, or $m < 2$ and $n \geq 2$, the potential has two degenerate minima, whereas in the cases with both $m\geq2$ and $n\geq2$, the potential features three degenerate minima. 
Such potentials lead to domain walls, see~\cite{Cvetic:1991vp,Cvetic:1992bf,Cvetic:1992cv} for early works 
and \cite{King:2024lki} for a recent study.
We discuss them in detail in the next section.

Now we consider the $\mathcal{N}=1$ supergravity framework.  To begin with, we extract the combination $\mathcal{F}_\tau$ in the supergravity potential in eq.~\eqref{eq:sugra-potential} that controls the $F$-term contribution, namely,
\begin{equation}
 \mathcal{F}_\tau \equiv i \mathcal{H}'(\tau) + \frac{3}{2\pi} \mathcal{H}(\tau) \hat{G}_2(\tau,\btau)\,,
 \label{eq:Ftau-def}
\end{equation}
where we have set $k_W=3$. Since $D_\tau W$ differs from $\mathcal{F}_\tau$ only by an everywhere non-vanishing prefactor, the SUSY vacuum condition in the $\tau$ direction, $D_\tau W=0$, is equivalent to $\mathcal{F}_\tau=0$. In a general $\mathcal{N}=1$ supergravity framework, the first derivative of the scalar potential reads
\begin{equation}
 \partial_i V = e^{K/\bp^2}\left(D_iD_jW K^{j\bar k}D_{\bar k}\overline W
 -2\frac{D_iW\overline W}{\bp^2}\right)\,,
 \label{eq:sugra-dV-identity}
\end{equation}
and hence every point satisfying $D_\tau W=0$ is automatically a stationary point of $V$.  At such a point,
\begin{equation}
 V\big|_{D_\tau W=0} = -3e^{K/\bp^2}\frac{\abs{W}^2}{\bp^2}\,.
 \label{eq:susy-vacuum-energy}
\end{equation}
Thus a SUSY vacuum is Minkowski if $W=0$, while it is anti-de Sitter (AdS) if $W\neq0$.

At the fixed points $\tau=i$ and $\tau=\omega$, the function $\hat{G}_2$ vanishes, so the SUSY vacuum condition
$\mathcal{F}_\tau = 0$ reduces to $\mathcal{H}'=0$, see eq.~\eqref{eq:Ftau-def}.  Once this condition is satisfied, the vacuum energy is determined by the value of $\mathcal{H}$, or equivalently by $W$.  
At $\tau=i$, one has
$J(i)=1$.  For $m\geq2$, both $\mathcal{H}'(i)=0$ and $\mathcal{H}(i)=0$, and the vacuum is Minkowski.  For $m=0$, $\mathcal{H}'(i)=0$ but $\mathcal{H}(i)\neq0$, so the vacuum is AdS.  For $m=1$, instead, $\mathcal{H}'(i)\neq0$, and the point is not a SUSY vacuum.  Similarly, at $\tau=\omega$, one has
$J(\omega)=0$. The point is a Minkowski vacuum for $n\geq2$ and a SUSY AdS stationary point for $n=0$,\footnote{For $m\neq0$ and $n=0$, the Hessian at $\tau=\omega$ with respect to $\re\tau$ and $\im\tau$ is negative definite, so this SUSY stationary point is a local maximum of the supergravity potential. Non-SUSY minima occur in the vicinity of $\omega$~\cite{Novichkov:2022wvg}.} while for $n=1$ the point fails the condition $\mathcal{H}'(\omega)=0$ and is not a SUSY vacuum. The above results agree with those obtained in Refs.~\cite{Cvetic:1991qm,Novichkov:2022wvg,Leedom:2022zdm,King:2023snq}.

The SUSY vacua located away from the fixed points are shifted with respect to their global SUSY positions.  Dividing eq.~\eqref{eq:Ftau-def} by $\mathcal{H}$ away from the zeroes of $\mathcal{H}$ gives
\begin{equation}
 \frac{\mathcal{F}_\tau}{\mathcal{H}} = i J'(\tau)\left[\frac{m}{2}\frac{1}{J(\tau)-1}+\frac{n}{3}\frac{1}{J(\tau)}\right]
 +\frac{3}{2\pi}\hat{G}_2(\tau,\btau)\,.
 \label{eq:Ftau-over-H}
\end{equation}
In the global SUSY limit the second term is absent, and the vacuum is precisely at $\tau_0^{(m,n)}$ discussed above, with
\begin{equation}
 J(\tau_0^{(m,n)})= \frac{2n}{3m+2n}\,.
 \label{eq:global-j0}
\end{equation}
In $\mathcal{N}=1$ supergravity the corresponding vacuum $\tau_*^{(m,n)}$ is instead determined by
\begin{equation}
 i J'(\tau_*^{(m,n)})\left[\frac{m}{2}\frac{1}{J(\tau_*^{(m,n)})-1}
 +\frac{n}{3}\frac{1}{J(\tau_*^{(m,n)})}\right]
 +\frac{3}{2\pi}\hat{G}_2(\tau_*^{(m,n)},\btau_*^{(m,n)})=0\,.
 \label{eq:shifted-sugra-vacuum}
\end{equation}
For $m,n\geq1$, this equation has a solution on the unit arc close to $\tau_0^{(m,n)}$. For instance, for $(m,n)=(1,1)$, the unique vacuum in the global SUSY case is located at
\begin{equation}
 J(\tau_0^{(1,1)})=\frac{2}{5}=0.4\,,\qquad
 \tau_0^{(1,1)}\approx -0.2400+0.9708i\,,
\end{equation}
whereas in supergravity solving eq.~\eqref{eq:shifted-sugra-vacuum} gives
\begin{equation}
 J(\tau_*^{(1,1)})\approx 0.408\,, \qquad
 \tau_*^{(1,1)}\approx -0.2378+0.9713i\,,
\end{equation}
which corresponds to a SUSY AdS vacuum. As a second example, which will be our main focus in the following, we consider the case $\mathcal{H}(\tau)=(J(\tau)-1)J(\tau)$ corresponding to $(m,n)=(2,3)$.  In the global SUSY limit the intermediate vacuum $\tau_0^{(2,3)}$ lies at
$J=1/2$.  In supergravity it is shifted to a nearby point $\tau_*^{(2,3)}$ with
$J\approx0.503$, where $D_\tau W=0$ and $V<0$.

Together with the analysis of the fixed points above, we find that the number of SUSY stationary points on the unit arc is the same in the global SUSY limit and in supergravity except for $(m,n)=(0,0)$. The shape of the supergravity potential along the unit arc is shown in Fig.~\ref{fig:potential} in red.

\subsection{Dilaton contribution as a bias term}
\label{sec:bias}
%
In the presence of a dilaton $S$, the Kähler potential and the superpotential 
are modified as follows:
\begin{align}
 K(\tau,\btau,S,\bS) &= - 3 \Lambda_K^2 \ln \left(-i\tau + i\btau\right) 
 + \bp^2 K_\mathrm{dil}(S,\bS)\,, 
 \label{eq:KS}\\[0.2cm]
 W(\tau,S) &= \Lambda_W^3 \frac{\mathcal{H}(\tau) \Omega(S)}{\eta(\tau)^{2 k_W}}\,. 
 \label{eq:WS}
\end{align}
We assume that the dilaton is stabilised. Using eq.~\eqref{eq:V}, for the scalar potential we find
\begin{equation}
 V(\tau,\btau) = \frac{\Lambda_V^4}{(2\im\tau)^{k_W} \abs{\eta(\tau)}^{4k_W}} 
 \left[\abs{i \mathcal{H}'(\tau) + \frac{k_W}{2\pi} \mathcal{H}(\tau) \hat{G}_2(\tau,\btau)}^2 \frac{(2\im\tau)^2}{3} +\frac{k_W}{3} (A - 3) \abs{\mathcal{H}(\tau)}^2\right]\,,
 \label{eq:VA}
\end{equation}
where $\Lambda_V^4 \equiv \Lambda_W^6 e^{K_\mathrm{dil}} \abs{\Omega}^2/\Lambda_K^2$ defines the overall scale of the potential, and 
\begin{align}
 A = A(S,\bS) = K_\mathrm{dil}^{S\bS}\, \frac{\abs{\Omega_S+K_{\mathrm{dil},S}\Omega}^2}{\abs{\Omega}^2}
 \label{eq:Adef}
\end{align}
parameterises the dilaton contribution to the modulus potential. 
In the present work, we treat it as a free parameter. 
From eq.~\eqref{eq:VA} it follows that $V(\tau,\btau) \geq 0$ as long as $A \geq 3$.

In the global SUSY limit, $k_W \to 0$, and $A$ disappears from the expression 
for the potential, cf.~eq.~\eqref{eq:VSUSY}, unless $A$ is parametrically $1/k_W$.
This latter possibility has been advocated in~\cite{King:2024lki}, 
where the following form of $V$ has been suggested:
\begin{equation}
 V(\tau,\btau) = \frac{4\Lambda_W^6}{3\Lambda_K^2} \left(\im\tau\right)^2 \abs{\mathcal{H}'(\tau)}^2 + \frac{\Lambda_W^6}{\bp^2} A \abs{\mathcal{H}(\tau)}^2\,,
 \label{eq:VASUSY}
\end{equation}
where we have used $k_W = 3\Lambda_K^2/\bp^2$ and absorbed $e^{K_\mathrm{dil}} \abs{\Omega}^2$ in $\Lambda_W^6$. 
Since, in general, $|\mathcal{H}(\tau)|^2$ takes different values at the minima of the potential 
without the dilaton, the last term in eq.~\eqref{eq:VASUSY} can lead to a bias term.
In the supergravity case, $k_W = 3$, and eq.~\eqref{eq:VA} returns
\begin{equation}
 V(\tau,\btau) = \frac{\Lambda_V^4}{(2\im\tau)^{3} \abs{\eta(\tau)}^{12}} 
 \left[\abs{i \mathcal{H}'(\tau) + \frac{3}{2\pi} \mathcal{H}(\tau) \hat{G}_2(\tau,\btau)}^2 \frac{(2\im\tau)^2}{3} +(A - 3) \abs{\mathcal{H}(\tau)}^2\right]\,.
 \label{eq:VASUGRA}
\end{equation}
\begin{figure}[t!]
\centering
\includegraphics[width=0.48\textwidth]{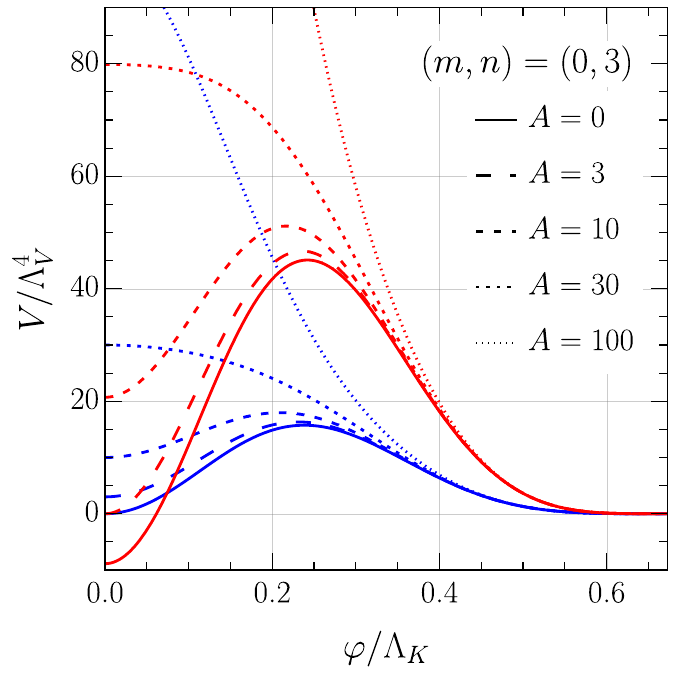}
\hfill
\includegraphics[width=0.48\textwidth]{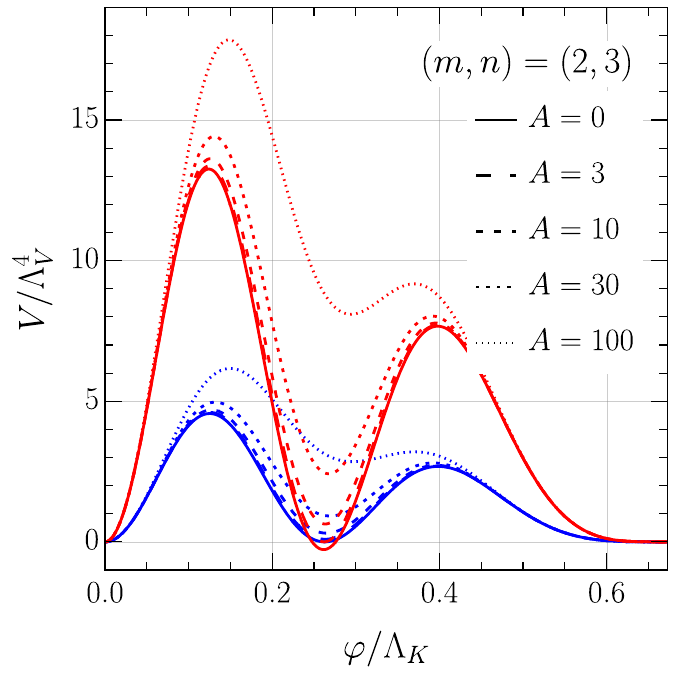}
\caption{Potential $V(\varphi)$ in the global SUSY framework (\textit{blue}) and in supergravity (\textit{red}) along the unit arc in the presence of the dilaton contribution $A(S,\bar{S})$, cf. eqs.~\eqref{eq:VASUSY} and \eqref{eq:VASUGRA}, which serves as a bias term. 
In the global SUSY case, the values of $A$ are in units of $\bp^2/\Lambda_K^2 = 3/k_W$.}
\label{fig:potentialA}
\end{figure}
In Fig.~\ref{fig:potentialA}, we show the potential $V(\varphi)$ 
along the unit arc for different values of $A$ 
in two representative cases: $(m,n)=(0,3)$ and $(m,n)=(2,3)$. In the former case studied in~\cite{King:2024lki}, the vacuum at the fixed point $\tau = i$ gets more and more uplifted with growing $A$. In the latter case, the same occurs for the vacuum at the intermediate point $\tau = \tau_0^{(2,3)}$ ($\tau = \tau_\ast^{(2,3)}$) 
in global SUSY (supergravity).

\section{Domain walls}
\label{sec:DWs}
%
As discussed in section~\ref{sec:potential}, modular-invariant potentials generically contain several degenerate vacua, which may lead to the formation of cosmological domain walls~\cite{Zeldovich:1974uw,Kibble:1976sj,Vilenkin:1984ib}. In SUSY, domain walls connecting different SUSY vacua can be BPS objects, which saturate a Bogomol'nyi bound~\cite{Bogomolny:1975de} and obey first-order equations~\cite{Cvetic:1992bf,Cvetic:1996vr}.  These equations imply the second-order equations of motion~\cite{Cvetic:1996vr}.  In this sense, static BPS walls are protected by SUSY, and their tension is determined by a boundary term evaluated in the two vacua.

There is, however, an important distinction between the global SUSY and supergravity theories.  In the global case, the space-time metric is fixed and a static wall requires the usual equality of pressure on the two sides.  Since SUSY vacua in the global theory have $V=0$, this condition is automatically satisfied.  In supergravity, the metric also varies across the wall.  Static BPS walls may therefore interpolate between vacua with different potential energies, for example between a Minkowski vacuum and an AdS vacuum.  The non-trivial warp factor contributes to the gravitational mass and balances the pressure difference between the two sides of the wall~\cite{Cvetic:1992bf}. In the following, we study BPS walls in global SUSY and supergravity, and examine how the dilaton bias term modifies the wall solutions, including configurations with a dS world-volume.

\subsection{Global SUSY domain walls}
\label{sec:SUSYDWs} 
Let us first recall the static planar wall solution in global SUSY. We assume that the wall lies in the $(x,y)$ plane, with the modulus profile $\tau=\tau(z)$ depending only on the transverse coordinate $z$. Its tension is given by 
\begin{align}
 \sigma = & \int\limits_{-\infty}^{+\infty} dz\,
 \left(K_{\tau\btau}\partial_z\tau\partial_z\btau
 +K^{\tau\btau}\partial_\tau W\partial_{\btau}\overline W\right) \nonumber \\
 = & \int\limits_{-\infty}^{+\infty} dz\,
 K_{\tau\btau}
 \left|\partial_z\tau-e^{i\alpha}K^{\tau\btau}\partial_{\btau}\overline W\right|^2
 +2\operatorname{Re}\left(e^{-i\alpha}\Delta W\right) \, ,
 \label{eq:sigma_SUSY}
\end{align}
where in the second line we have introduced an arbitrary constant phase $\alpha$ 
and defined
\begin{equation}
 \Delta W \equiv W(\tau(z=+\infty))-W(\tau(z=-\infty)) \,,
\end{equation}
see, e.g., Ref.~\cite{Cvetic:1991vp}.
Choosing $\alpha$ such that $e^{-i\alpha}\Delta W=\abs{\Delta W}$, eq.~\eqref{eq:sigma_SUSY} indicates a bound $\sigma\geq 2\abs{\Delta W}$, which is saturated if
\begin{equation}
 \partial_z\tau=e^{i\alpha}K^{\tau\btau}\partial_{\btau}\overline W\,.
 \label{eq:global-BPS-tau}
\end{equation}
This is the BPS equation that $\tau$ satisfies. For a BPS wall, the tension therefore reduces to
\begin{equation}
 \sigma=2\abs{\Delta W}\,.
 \label{eq:global-BPS-tension}
\end{equation}
Moreover, the phase of $\partial_zW$ should be constant along a BPS trajectory.  Equivalently, the image of the wall trajectory in the complex $W$ plane is a straight segment.

As shown in Fig.~\ref{fig:potential}, in the global SUSY limit, all SUSY vacua lie on the unit arc.  In fact, symmetry ensures that a wall trajectory starting on the unit arc with a tangent initial direction remains on it. To see this, note that both the scalar potential and the Kähler metric are invariant under $\mS$ and CP,  and hence under their composition, $\tau\to1/\btau$. The points left unchanged by this transformation lie precisely on the unit arc, $\abs\tau=1$, and near the unit arc the transformation acts as a reflection across it. A trajectory that starts on the unit arc and moves tangent to it is thus mapped to a solution with the same starting point and direction, hence to itself. The global SUSY wall problem for the adjacent vacua considered here is therefore reduced to a single real canonical field $\varphi(z)$, introduced in eq.~\eqref{eq:phican}. The second-order equation of $\varphi(z)$ admits the first integral:
\begin{equation}
 \frac12 (\partial_z\varphi)^2=V(\varphi)\,,
 \label{eq:global-first-integral}
\end{equation}
which applies to both BPS and non-BPS static domain walls in the global SUSY limit.

\begin{figure}[t!]
\centering
\includegraphics[width=\textwidth]{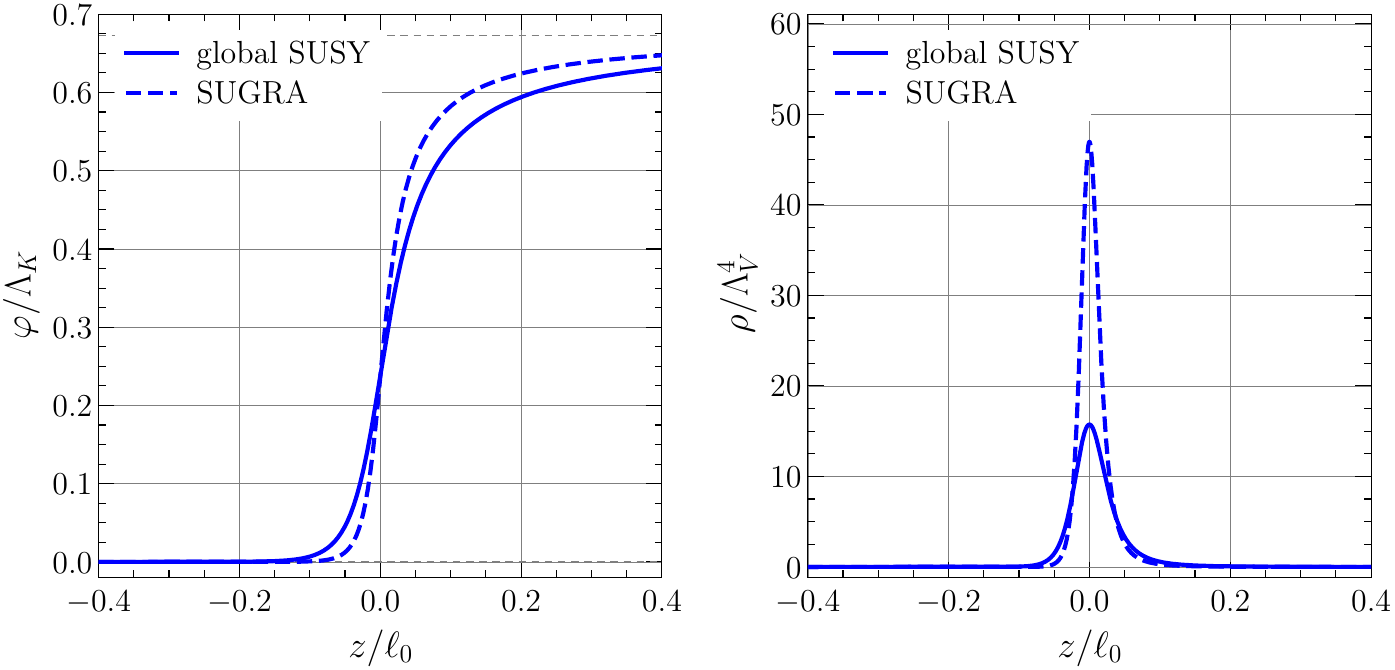}
\caption{Profiles of the global SUSY (\textit{solid curve}) and supergravity (\textit{dashed curve}) BPS walls connecting $\tau=i$ to $\tau=\omega$ for $(m,n)=(0,3)$, for which $\mathcal{H}(\tau)=J(\tau)$.  
The \textit{left panel} shows the canonically normalised field $\varphi$ as a function of $z$, where $\ell_0\equiv\Lambda_K^2/\Lambda_W^3$.  The \textit{right panel} shows the local gradient-energy density $\rho$ as a function of $z$, in units of $\Lambda_V^4 = \Lambda_W^6/\Lambda_K^2$. In global SUSY, $\rho=\frac12(\partial_z\varphi)^2$, while in supergravity, $\rho=\frac12(\partial_r\varphi)^2=\frac{1}{2b^2}(\partial_z\varphi)^2$, where $dr=b(z)\,dz$ defines the proper-distance coordinate and $b(z)$ is the warp factor.}
\label{fig:2v-profile}
\end{figure}
\begin{figure}[t!]
\centering
\includegraphics[width=\textwidth]{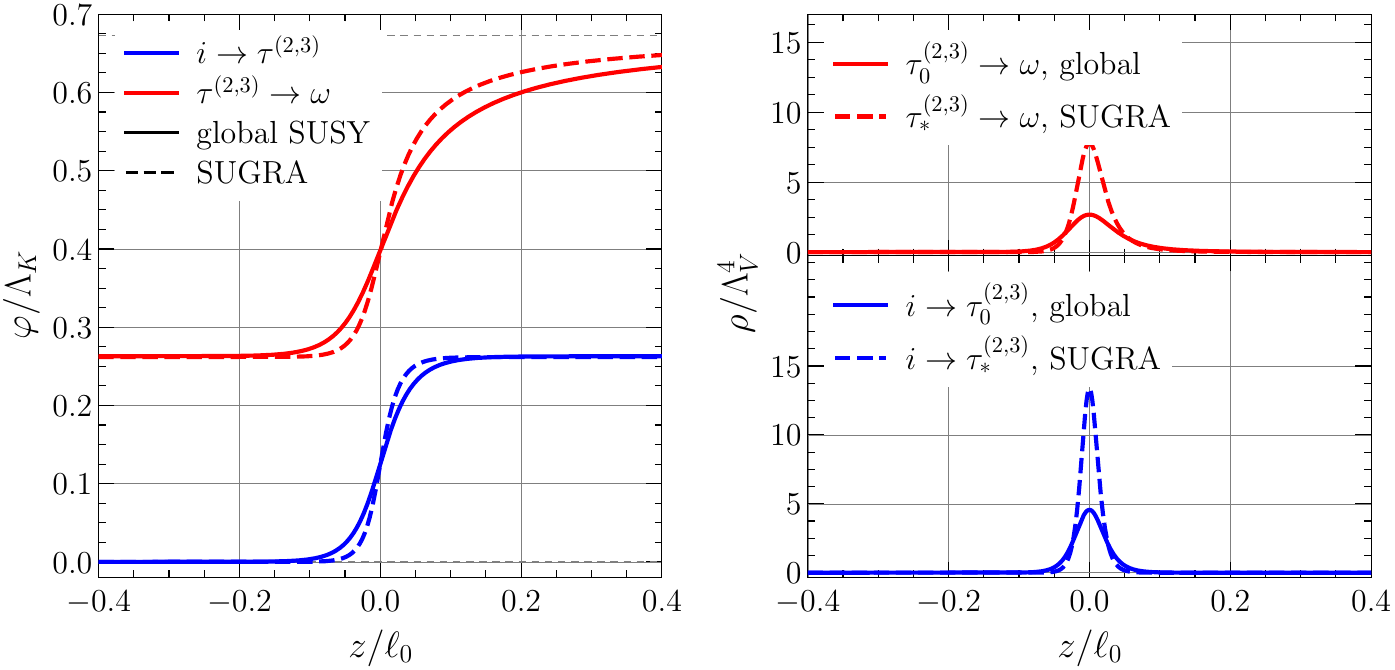}
\caption{Profiles of the two elementary walls for $(m,n)=(2,3)$ in the global SUSY case (\textit{solid curve}) and supergravity case (\textit{dashed curve}), with $\mathcal{H}(\tau)=(J(\tau)-1)J(\tau)$.  The \textit{blue} and \textit{red curves} correspond to the $i|\tau_0^{(2,3)}$ ($i|\tau_*^{(2,3)}$) and $\tau_0^{(2,3)}|\omega$ ($\tau_*^{(2,3)}|\omega$) walls, respectively. 
The two profiles are centred separately at $z=0$.  The \textit{left panel} shows $\varphi$ against $z$, with $\ell_0\equiv\Lambda_K^2/\Lambda_W^3$, while the \textit{right panel} shows the local gradient-energy density $\rho$ against $z$ in units of $\Lambda_V^4 = \Lambda_W^6/\Lambda_K^2$. As in Fig.~\ref{fig:2v-profile}, $\rho=\frac12(\partial_z\varphi)^2$ in global SUSY and $\rho=\frac12(\partial_r\varphi)^2$ in supergravity, with $dr=b(z)\,dz$.}
\label{fig:3v-profile}
\end{figure}
We now focus on domain walls connecting vacua within a single fundamental domain. We numerically solve the BPS equation~\eqref{eq:global-BPS-tau} along the unit arc for the cases $(m,n)=(0,3)$ and $(m,n)=(2,3)$, which correspond to one and two types of elementary BPS walls, respectively.  To be more explicit, we fix the translational freedom by setting $z=0$ at the maximum of the potential between the two vacua, and integrate the first-order equation in both directions. The results are shown in Figs.~\ref{fig:2v-profile} and \ref{fig:3v-profile} 
for the cases $(m,n)=(0,3)$ and $(m,n)=(2,3)$, respectively.

The former case has been discussed in detail in~\cite{King:2024lki}. In this case, the domain wall solution interpolates between $\varphi(-\infty)=0$ and $\varphi(+\infty)=\sqrt3 \Lambda_K \ln3/(2\sqrt2)$, corresponding respectively to $\tau=i$ and $\tau=\omega$. The resulting profile is asymmetric, inheriting the intrinsic asymmetry of the potential~\cite{King:2024lki}. The right panel of Fig.~\ref{fig:2v-profile} shows the corresponding gradient-energy density profiles, $\rho=\frac{1}{2}(\partial_z\varphi)^2$. In the global SUSY case, eq.~\eqref{eq:global-first-integral} implies that the total energy density $\varepsilon=\frac{1}{2}(\partial_z\varphi)^2 + V(\varphi)$ is twice the gradient-energy density. The wall thickness is determined by the gaugino condensation scale $\Lambda_W$ and the Kähler scale $\Lambda_K$. We use $\Delta z_-$ and $\Delta z_+$ to denote the half-thicknesses measured from $z=0$, defined by the distance required to accumulate $64.38\%$ of the energy on each side~\cite{Fu:2024jhu}. The total thickness of the wall is then $\Delta z_\mathrm{wall} = \Delta z_- + \Delta z_+$. Numerical results indicate 
\begin{align}
 \Delta z_- \simeq 0.0207\,\ell_0\,, \qquad
 \Delta z_+ \simeq 0.0299\,\ell_0\,, \qquad
 \Delta z_\mathrm{wall} \simeq 0.0506\,\ell_0\,.
\end{align}

The latter case with $(m,n)=(2,3)$ contains two types of elementary BPS walls connecting adjacent vacua within a single fundamental domain. We solve separately the BPS equations for the walls connecting $i$ to $\tau_0^{(2,3)}$ and $\tau_0^{(2,3)}$ to $\omega$, obtaining two distinct domain wall profiles whose half-thicknesses are
\begin{align}
 i|\tau_0^{(2,3)}: &\qquad \Delta z_-\simeq0.0202\,\ell_0 \, ,
 \qquad \Delta z_+\simeq0.0219\,\ell_0\, ,
 \qquad \Delta z_\mathrm{wall}\simeq0.0421\,\ell_0\, , \\
 \tau_0^{(2,3)}|\omega: &\qquad \Delta z_-\simeq0.0289\,\ell_0\, ,
 \qquad \Delta z_+\simeq0.0456\,\ell_0\,, 
 \qquad \Delta z_\mathrm{wall}\simeq0.0745\,\ell_0\, .
\end{align}
The wall connecting $\tau=i$ and $\tau=\tau_0^{(2,3)}$ is more symmetric than 
that connecting $\tau=\tau_0^{(2,3)}$ and $\tau=\omega$, 
cf.~the potential in the right panel of Fig.~\ref{fig:potentialA}.

\begin{table}[t!]
\centering
\renewcommand{\arraystretch}{1.25}
\begin{tabular}{@{}p{0.17\textwidth}p{0.28\textwidth}p{0.37\textwidth}@{}}
\toprule
$(m,n)$ & Walls between modular-inequivalent vacua & Walls between modular images \\
\midrule
$(0,0)$ & $V\equiv0$ & --- \\
$(0,1)$ & --- & $i|(\mS\mT) i$ \\
$(1,0)$ & --- & $\omega| \mS\omega$ \\
$(1,1)$ & --- & $\tau_0| \mS\tau_0$, $\tau_0|(\mS\mT)\tau_0$ \\
$(0,n\geq2)$ & $i|\omega$ & --- \\
$(m\geq2,0)$ & $i|\omega$ & --- \\
$(1,n\geq2)$ & $\tau_0|\omega$ & $\tau_0| \mS\tau_0$ \\
$(m\geq2,1)$ & $i|\tau_0$ & $\tau_0|(\mS\mT)\tau_0$ \\
$(m\geq2,n\geq2)$ & $i|\tau_0$, $\tau_0|\omega$ & --- \\
\bottomrule
\end{tabular}
\caption{Elementary BPS walls in global SUSY, where $\tau_0\equiv\tau_0^{(m,n)}$, $\mS\tau=-1/\tau$ and $(\mS\mT)\tau=-1/(\tau+1)$. A dash denotes the absence of an elementary BPS wall.}
\label{tab:global-wall-classification}
\end{table}

So far, we have discussed walls between modular-inequivalent vacua within a fundamental domain for different values of $m$ and $n$. The possible elementary BPS walls in global SUSY are summarised in Table~\ref{tab:global-wall-classification}, while the classification of domain walls in supergravity is similar. However, a single vacuum representative in the fundamental domain does not exclude BPS walls between its modular images. Domain walls connecting modular images in different fundamental domains were discussed in Refs.~\cite{Cvetic:1991vp,Cvetic:1992hb,Cvetic:1992cv,Cvetic:1996vr}. Here we determine the conditions for elementary BPS walls between modular images to exist and classify the allowed connections for the different $(m,n)$ considered above, again in global SUSY. For a SUSY vacuum $v$, one has $W(\mS v) = (-1)^m W(v)$ and $W((\mS\mT)v) = e^{-2\pi i\,n/3} W(v)$. In particular, $W(\mS v)=-W(v)$ for $m=1$ and $W((\mS\mT) v)=e^{-2\pi i/3}W(v)$ for $n=1$. Therefore, according to eq.~\eqref{eq:global-BPS-tension}, BPS walls with nonzero tension may form between the vacuum and its modular images, which are also listed in Table~\ref{tab:global-wall-classification}. Some remarks are in order.
\begin{itemize}
\item A nonzero $\Delta W$ is only a necessary condition. An elementary BPS wall requires that the straight segment joining the two critical values in the $W$ plane admit a continuous lift connecting the specified vacua in the $\tau$ plane, without passing through another critical point of $W$. For the superpotential considered here, this condition allows connections between modular images only of the $\mS$ type with $m=1$ or the $\mS\mT$ type with $n=1$, as listed in Table~\ref{tab:global-wall-classification}.
For other choices of $m$ and $n$, even when $\Delta W\neq0$, the lifts from the initial vacuum either encounter an intermediate vacuum at $W=0$ or fail to reach the specified modular image of the initial vacuum. Hence no BPS elementary wall between modular images exists in these cases. 
\item The $\mS$-type and $\mS\mT$-type walls have different trajectories in the $\tau$ plane. For the $\mS$-type walls, the trajectory lies on the unit arc, in agreement with the symmetry argument given above. Along this trajectory, $W$ follows the straight segment from $W(v)$ to $-W(v)$ through $W(i)=0$. For the $\mS\mT$-type walls, instead, the symmetric path through $\omega$ would map onto the broken line $W(v)\to0\to e^{-2\pi i/3}W(v)$, which is not a straight segment and hence cannot describe a BPS wall. The BPS trajectory connecting $v$ and $(\mS\mT)v$ therefore leaves the unit arc and crosses the interior of the upper half-plane, without passing through the fixed point $\omega$.
\item The $\mS$-type and $\mS\mT$-type walls are associated with the residual subgroups $\langle \mS\rangle\simeq Z_2$ at $\tau=i$ and $\langle \mS\mT\rangle\simeq Z_3$ at $\tau=\omega$, respectively.%
\footnote{Since we are interested in the action of modular transformations on $\tau$, 
the modular group is PSL$(2,Z)$, rather than SL$(2,Z)$, and the residual symmetries 
at $\tau=i$ and $\tau=\omega$ generated by $\mS$ and $\mS\mT$, respectively, 
are $Z_2$ and $Z_3$, rather than $Z_4$ and $Z_3\times Z_2$.}
In string compactifications, modular symmetry is generally regarded as a gauge symmetry~\cite{Dine:1988nrl,Kugo:1992md}, so modular images represent the same physical vacuum. Planck-suppressed operators must respect this gauge symmetry and cannot lift the degeneracy between these images~\cite{Krauss:1988zc}, unlike operators that explicitly break a global discrete symmetry. Consequently, a wall can end on a string whose holonomy relates the field values on its two sides~\cite{Kibble:1982dd,Alford:1992yx}, namely, on a $Z_2$ string with holonomy $\mS$ for $\mS$-type walls and on a $Z_3$ string with holonomy $\mS\mT$ for $\mS\mT$-type walls. Provided a suitable string network is present, the resulting walls bounded by strings can fragment and decay rapidly once wall tension dominates their dynamics~\cite{Cvetic:1992cv}. This provides a decay channel without a vacuum bias, although if the string boundaries must instead be nucleated, the decay rate can be strongly suppressed by the string tension~\cite{Heidenreich:2021xpr}.
\end{itemize}

\subsection{Supergravity domain walls}
\label{subsec:sugra-DW}
%
In supergravity the wall backreacts on the metric. As a result, the metric depends on the spatial coordinate.  We use the conformally flat metric
\begin{equation}
 ds^2=b^2(z)\left(dt^2-dx^2-dy^2-dz^2\right) ,
 \label{eq:sugra-wall-metric}
\end{equation}
where $b(z)>0$ is the warp factor and we adopt the metric convention $(+,-,-,-)$.  The BPS equations follow from the vanishing of the fermion variations.  For one modulus they can be written as~\cite{Cvetic:1992bf,Cvetic:1992cv}
\begin{align}
 \partial_z\tau &= -\zeta b\, e^{K/(2\bp^2)}\abs W\,
 K^{\tau\btau}\overline{\left(\frac{D_\tau W}{W}\right)}\,,
 \label{eq:sugra-BPS-tau}\\
 \partial_z\ln b &= \zeta b\,e^{K/(2\bp^2)}\frac{\abs W}{\bp^2}\,,
 \label{eq:sugra-BPS-alpha}
\end{align}
where $\zeta=\pm1$ specifies the orientation of the wall and can only change its sign at $W=0$.  Moreover, eq.~\eqref{eq:sugra-BPS-tau} implies the phase condition, wherever $W\neq0$,
\begin{equation}
 \im\left(\partial_z\tau\frac{D_\tau W}{W}\right)=0\,.
 \label{eq:sugra-phase-condition}
\end{equation}
This is the supergravity counterpart of the condition that the trajectory in the $W$ plane is a segment in the global SUSY case.

It is convenient to define the K\"ahler-invariant real superpotential $\mathcal{Z}(\tau,\btau)$ as
\begin{equation}
 \mathcal{Z}(\tau,\btau)\equiv e^{K/(2\bp^2)}\abs W\,.
\end{equation}
Then eq.~\eqref{eq:sugra-BPS-tau} implies
\begin{equation}
 \partial_z\mathcal{Z}
 =-\zeta b\,e^{K/\bp^2}K^{\tau\btau}\abs{D_\tau W}^2\,,
 \label{eq:sugra-Z-monotone}
\end{equation}
which indicates that $\mathcal{Z}$ is monotonic along a BPS trajectory with fixed $\zeta$. The BPS tension is determined by the boundary charge,
\begin{equation}
 \sigma=2\abs{\Delta(\zeta\mathcal{Z})}\,.
 \label{eq:sugra-BPS-tension}
\end{equation}
It follows immediately that if $W=0$ at both SUSY vacua, they are Minkowski vacua and no elementary BPS wall with nonzero tension can connect them.  By contrast, eq.~\eqref{eq:susy-vacuum-energy} shows that a SUSY vacuum is AdS when $D_\tau W=0$ but $W\neq0$.  A SUSY Minkowski vacuum and a SUSY AdS vacuum may then be connected by a static BPS wall despite their different vacuum energies, since the associated pressure difference is balanced by the gravitational contribution encoded in the warp factor $b(z)$. The compensation can be made explicit in the $rr$ component of the Einstein equations,
\begin{equation}
 K_{\tau\btau}\partial_r\tau\partial_r\btau-V
 -3\bp^2\left(\partial_r\ln b\right)^2=0\,,
 \label{eq:sugra-normal-pressure}
\end{equation}
where $r$ is the proper-distance coordinate, defined by $dr=b\,dz$.
At a SUSY vacuum, the two contributions are
\begin{equation}
 -V_\mathrm{SUSY}=\frac{3\mathcal{Z}^2}{\bp^2}\,,
 \qquad
 -3\bp^2\left(\partial_r\ln b\right)^2
 =-\frac{3\mathcal{Z}^2}{\bp^2}\,,
 \label{eq:sugra-vacuum-pressure-cancellation}
\end{equation}
and cancel exactly in
eq.~\eqref{eq:sugra-normal-pressure}. Hence $\partial_r\ln b\neq0$ wherever $\mathcal{Z}\neq0$, and the warp factor $b(z)$ varies non-trivially along the $z$-direction.

\begin{figure}[t!]
\centering
\includegraphics[width=\textwidth]{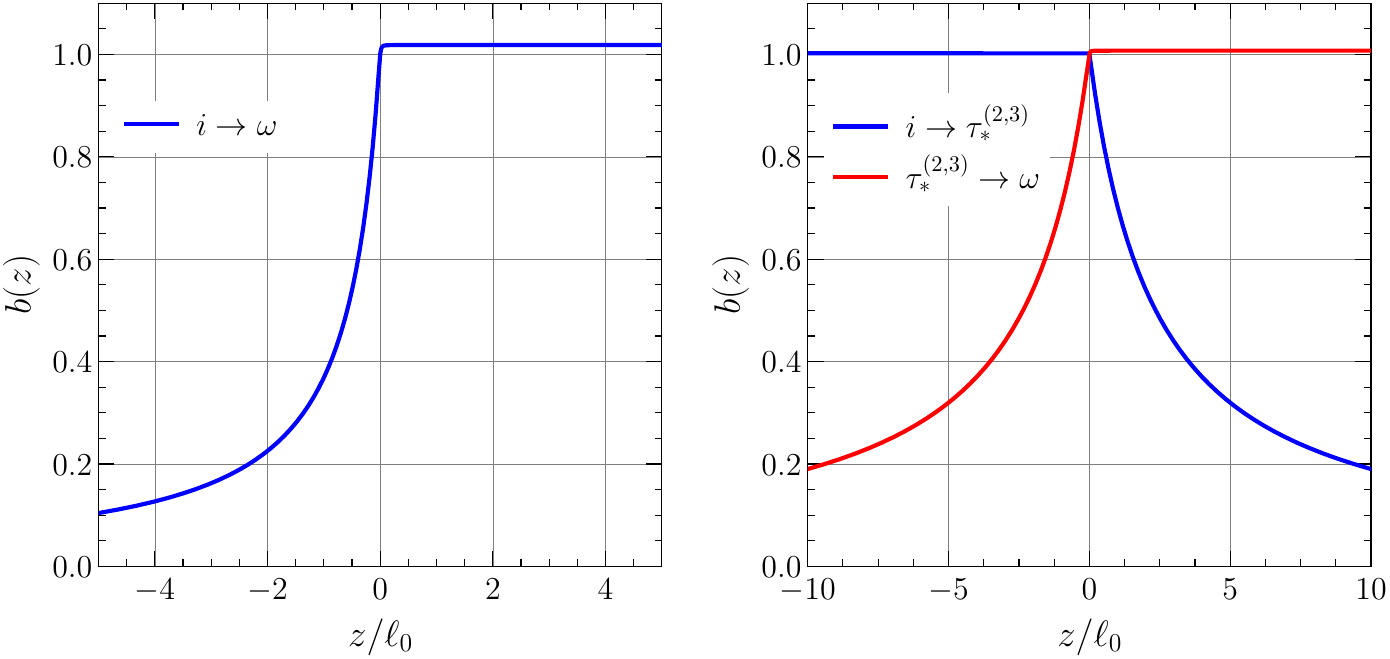}
\caption{Profiles of the warp factor $b(z)$ for elementary BPS walls in supergravity.  The \textit{left panel} shows the single $i|\omega$ wall for $(m,n)=(0,3)$ and $\mathcal{H}(\tau)=J(\tau)$.  
The \textit{right panel} shows the $i|\tau_*^{(2,3)}$ and $\tau_*^{(2,3)}|\omega$ walls for $(m,n)=(2,3)$ and $\mathcal{H}(\tau)=(J(\tau)-1)J(\tau)$.}
\label{fig:sugra-3v-warp}
\end{figure}
We show representative numerical solutions using dashed curves for the $(m,n)=(0,3)$ (one wall type) and $(m,n)=(2,3)$ (two wall types) cases in supergravity in Figs.~\ref{fig:2v-profile} and \ref{fig:3v-profile}, respectively. The profiles of $\varphi$ are qualitatively similar to those in global SUSY, whereas the peaks of the gradient-energy density differ, mainly because the BPS equations are driven by different effective superpotentials. In addition, we show the corresponding warp-factor profiles $b(z)$ for both cases in Fig.~\ref{fig:sugra-3v-warp}. The absolute normalisation of $b$ depends on the choice of coordinates. In the numerical calculation we fix this freedom by imposing $b(z=0)=1$. In the proper-distance coordinate $r$, the BPS equations along the unit arc take the form
\begin{equation}
 \partial_r\varphi=-2\zeta\,\partial_\varphi\mathcal{Z}\,,
 \qquad
 \partial_r\ln b=\frac{\zeta\mathcal{Z}}{\bp^2}\,.
\end{equation}
At the Minkowski vacuum, both $\varphi$ and $b$ approach constants, with $b$ approaching a nonzero value. At the AdS vacuum, $\varphi$ approaches its vacuum value while $b$ does not tend to a constant. Instead, $\partial_r\ln b$ approaches a nonzero constant.

The non-trivial warp factor also exposes a qualitative difference between the spatial configurations of the walls supported in global SUSY and in supergravity.  Provided that the degenerate vacua are populated in the early universe, global-SUSY walls can form a long-lived network whose evolution approximately approaches the scaling regime~\cite{Vilenkin:2000jqa,Saikawa:2017hiv}. In supergravity, however, Minkowski and AdS domains cannot alternate in a static planar network, since any alternating sequence of more than two walls would contain a finite AdS region bounded by two Minkowski regions. To see why the latter is excluded, we note that the Einstein equations along the unit arc imply~\cite{Cvetic:1996vr}
\begin{equation}
 U''=-\frac{\varphi'^2}{2\bp^2}\leq0\,,
 \label{eq:U-second}
\end{equation}
where $U\equiv\ln b$ and primes denote derivatives with respect to $r$. At both asymptotic Minkowski vacua, $\varphi'\to0$ and $V\to0$, so eq.~\eqref{eq:sugra-normal-pressure} requires
$U'(-\infty)=U'(+\infty)=0$. Integrating eq.~\eqref{eq:U-second} therefore gives
\begin{equation}
 0=U'(+\infty)-U'(-\infty)
 =-\frac{1}{2\bp^2}\int_{-\infty}^{+\infty}\varphi'^2\,dr\,.
 \label{eq:ads-slab-no-go}
\end{equation}
The non-negative integrand must vanish, leaving only a constant scalar field. Thus no static planar configuration containing a finite AdS region bounded on both sides by walls connecting to asymptotically Minkowski regions exists, irrespective of whether the walls are BPS or satisfy the thin-wall approximation. The above argument applies only to static wall networks within the planar ansatz and does not exclude time-dependent spatial configurations consisting of Minkowski and AdS domains~\cite{Cvetic:1992jk,Cvetic:1993xe,Cvetic:1996vr}.

\subsection{Biased domain walls}
\label{subsec:biased-DW}
%
A stable domain wall network approaches a scaling regime in which its characteristic separation is of order the Hubble radius, $L\sim H^{-1}$.  Let $\mathcal{A}$ denote the comoving wall area per unit comoving volume.  The domain wall energy density is then~\cite{Vilenkin:2000jqa,Saikawa:2017hiv}
\begin{equation}
 \rho_\mathrm{DW} \simeq \frac{\sigma\,\mathcal{A}\,a^2}{a^3}
 =2\mathcal{S}\sigma H\, ,
 \qquad \text{with} \qquad 
 \mathcal{S}\equiv\frac{\mathcal{A}}{2aH}\,,
 \label{eq:dw-area-density}
\end{equation}
where $a$ is the scale factor and $\mathcal{S}$ is the dimensionless area parameter.  In the scaling regime, $\mathcal{S}$ is approximately constant and of order unity.  We consider the evolution of the network during radiation domination, where $a\propto t^{1/2}$ and $H = 1/(2t)$. Hence, $\rho_\mathrm{DW}\propto t^{-1}$ decreases more slowly than the radiation energy density, and the domain walls would eventually dominate the universe if they did not annihilate.  This is the domain wall problem~\cite{Zeldovich:1974uw}.  A standard way to avoid it is to introduce a bias in the potential that lifts the vacuum degeneracy\footnote{In supergravity, vacuum degeneracy should be understood in
a generalised sense that includes the gravitational contribution, as discussed in section~\ref{subsec:sugra-DW}.} and generates a volume-pressure difference between the two sides of the wall~\cite{Zeldovich:1974uw, Kibble:1976sj,Vilenkin:1981zs, Gelmini:1988sf, Larsson:1996sp}.  The resulting pressure forces the false-vacuum regions to shrink and drives the walls to annihilate.

For modular domain walls, as shown in Ref.~\cite{King:2024lki} and in section~\ref{sec:bias} of the present paper, a stabilised dilaton sector can contribute to the potential of $\tau$ in the form of $A|\mathcal{H}|^2$, with $A$ defined by eq.~\eqref{eq:Adef}, thereby acting as a potential bias. Since $A$ depends on the $F$-term of the dilaton $S$, a non-zero value of $A$ implies that SUSY is broken at vacua where ${\cal H}\neq0$. Ref.~\cite{King:2024lki} focused on the $(m,n)=(0,3)$ case and showed that the inclusion of the $A$ term indeed drives the domain walls to annihilate. This annihilation process can in turn source a characteristic stochastic GW background. In the following, we analyse the $(m,n)=(2,3)$ case in both global SUSY and supergravity, where the dilaton contribution uplifts the intermediate vacuum while leaving the two outer vacua degenerate.

\subsubsection{The global SUSY case} 
%
\begin{figure}[t!]
\centering
\includegraphics[width=\textwidth]{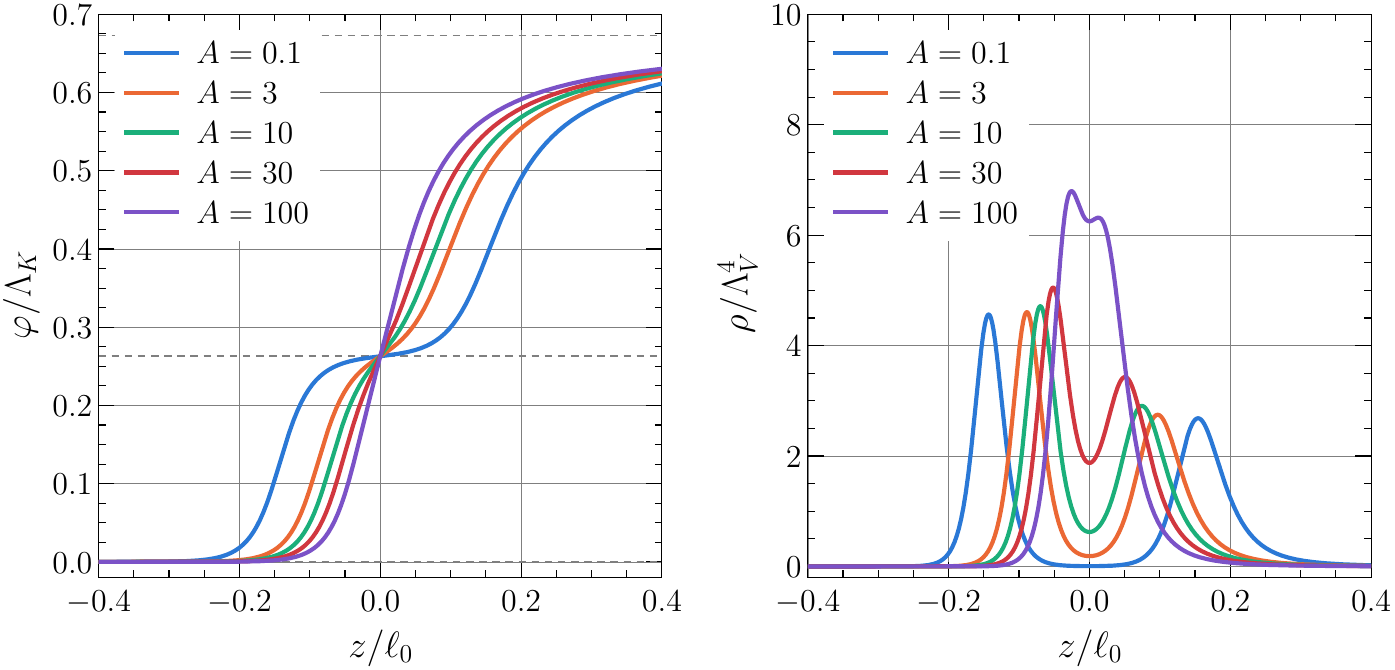}
\caption{Profiles of the non-BPS walls connecting $\tau=i$ and $\tau=\omega$ for $(m,n)=(2,3)$ in the global SUSY case with different values of the bias term $A$ (in units of $3/k_W$). The \textit{left panel} shows $\varphi$ against $z$, with $\ell_0\equiv\Lambda_K^2/\Lambda_W^3$, while the \textit{right panel} shows the gradient-energy density $\rho = \frac12(\partial_z\varphi)^2$ in units of $\Lambda_V^4 = \Lambda_W^6/\Lambda_K^2$.}
\label{fig:3v-biased-profile}
\end{figure}
The surviving degeneracy between $\tau=i$ and $\tau=\omega$ allows a static wall to connect these two vacua in the global SUSY case.  Unlike the unbiased configuration, the wall now crosses the uplifted intermediate region.  We obtain the non-BPS profiles from the first integral in eq.~\eqref{eq:global-first-integral}, by fixing $\tau(0)=\tau_0^{(2,3)}$ at $z=0$ and varying the value of $A$.  The resulting profiles are presented in Fig.~\ref{fig:3v-biased-profile}.

As shown in the left panel of Fig.~\ref{fig:3v-biased-profile}, the canonical field $\varphi$ passes through $\varphi(\tau_0^{(2,3)})$ with a non-zero spatial gradient.  Indeed, eq.~\eqref{eq:global-first-integral} indicates that $\frac12(\partial_z\varphi)^2=V(\tau_0^{(2,3)})>0$ there.  At small $A$, the profile shows a broad plateau around $\tau_0^{(2,3)}$ and the gradient-energy density has two separated peaks.  As $A$ increases, the plateau contracts and the peaks merge, yielding a composite wall connecting $i$ and $\omega$. Since the two outer vacua remain degenerate, the dilaton contribution
alone provides no vacuum-energy bias to drive the annihilation
of the surviving $i|\omega$ walls.

\subsubsection{The supergravity case}
\label{subsec:biased-sugra-DW}
%
The profiles in Fig.~\ref{fig:3v-biased-profile} obtained in the global SUSY case have no static supergravity counterpart whose world-volume is Minkowski.  
The dilaton contribution leaves both outer vacua as SUSY Minkowski vacua, so the argument leading to eq.~\eqref{eq:ads-slab-no-go} still
excludes a static planar wall connecting them for non-zero $A$. A curved wall world-volume, however, modifies the $rr$ component
of the Einstein equations and allows different boundary conditions. We therefore seek solutions with a three-dimensional dS world-volume, denoted by dS$_3$~\cite{Cvetic:1996vr,Bonjour:1999ds3}.  In proper-distance coordinates, the metric is
\begin{equation}
 ds^2=b^2(r)\left[dt^2-e^{2H_\mathrm{DW}t}\left(dx^2+dy^2\right)\right]-dr^2\,,
 \label{eq:ds3-metric}
\end{equation}
where $H_\mathrm{DW}>0$ is a constant.  We use the same warp-factor convention $b(r)=e^{U(r)}$ as above.  The scalar and Einstein equations become
\begin{align}
 \varphi''+3\frac{b'}{b}\varphi'&=\partial_\varphi V\,,
 \\
 b''&=-\frac{b}{3\bp^2}\left(\varphi'^2+V\right)\,,
 \label{eq:ds3-warp}\\
 b'^2-H_\mathrm{DW}^2&=\frac{b^2}{3\bp^2}\left(\frac12\varphi'^2-V\right)\,,
 \label{eq:ds3-constraint}
\end{align}
where the last equation arises from the $rr$ component of the Einstein equations, while eq.~\eqref{eq:ds3-warp} is obtained by combining it with the components along the wall. The transverse interval is bounded by two regular horizons at $r=r_-$ and $r=r_+$, with $b>0$ in between.  For $A>3$, the potential is non-negative and eq.~\eqref{eq:ds3-warp} gives $b''\leq0$, so the warp factor bends down from its interior maximum towards both horizons.
\begin{figure}[t!]
\centering
\includegraphics[width=\textwidth]{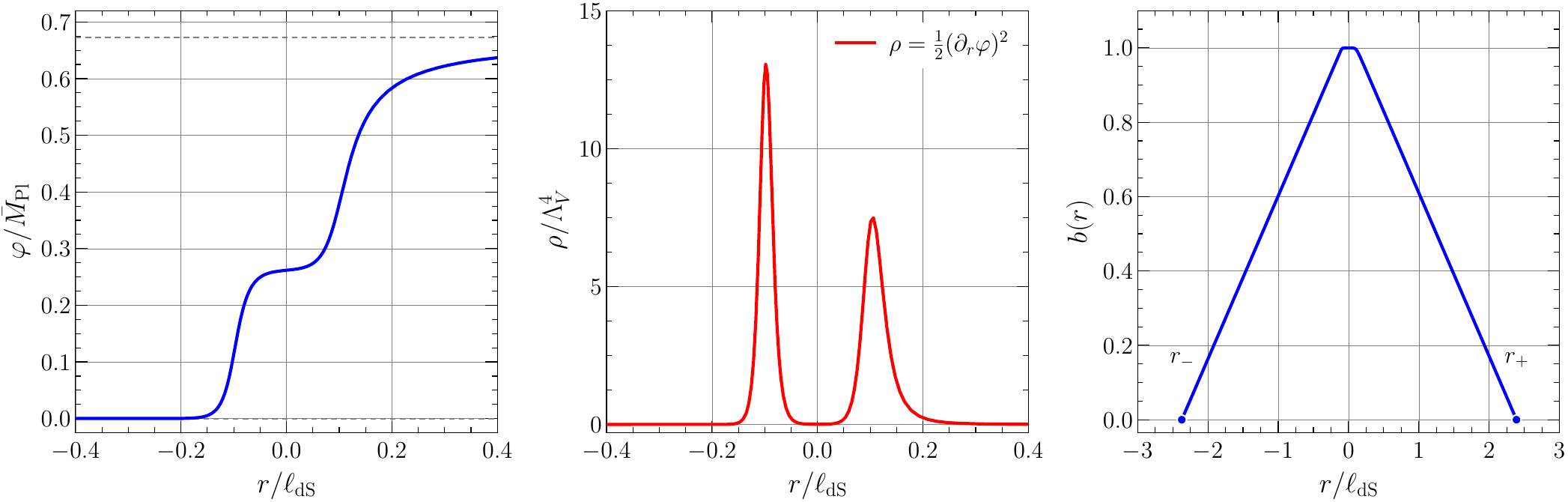}
\caption{Critical composite $i|\tau_*^{(2,3)}|\omega$ wall with a dS$_3$ world-volume in the $(m,n)=(2,3)$ case at $A_c\simeq6.214$.  The \textit{left panel} shows the
field profile near the wall core, the \textit{middle panel} the gradient-energy density $\rho\equiv\frac12(\partial_r\varphi)^2$, and the \textit{right panel} the warp factor across the interval between the two regular horizons.  We use $\ell_\mathrm{dS}=\bp/\Lambda_V^2$, set $r=0$ at the intermediate minimum of the potential and normalise $\max b=1$.  The dashed horizontal lines in the left panel mark the exact fixed-point vacua $\tau=i$ and $\tau=\omega$. }
\label{fig:3v-ds3-critical}
\end{figure}

At the regular horizons, we have $b(r_\pm)=0$, $b'(r_-)=H_\mathrm{DW}$, $b'(r_+)=-H_\mathrm{DW}$ and $\varphi'(r_\pm)=0$. We fix the overall normalisation of the warp factor by imposing $\max b=1$ and choose $r=0$ at the intermediate minimum of the potential. Then we integrate from the regular horizon on each side of the wall. Since the composite wall must pass through the intermediate vacuum $\tau_*^{(2,3)}$, every solution connecting the two horizons crosses the intermediate minimum $\varphi_m$, where we match the two solutions.  
We write $p=\varphi'$ and $g=b'/b=U'$, with derivatives taken in the direction of increasing $r$, from the left horizon to the right.  A smooth matching requires the continuity of $\varphi$ together with
\begin{equation}
 p_L=p_R\,,\qquad g_L=g_R\,.
 \label{eq:ds3-matching}
\end{equation}

At the matching position $r_m$, where $\varphi=\varphi_m$, eq.~\eqref{eq:ds3-constraint} gives
\begin{equation}
 \frac12p_m^2
 =V_m-3\bp^2\left(\frac{H_\mathrm{DW}^2}{b_m^2}-g_m^2\right)\geq0\,,
 \label{eq:ds3-crossing-pressure}
\end{equation}
where $V_m=V(\varphi_m)$, $b_m=b(r_m)$ and $g_m=g(r_m)$. The inequality requires the wall to maintain enough gradient energy to cross the uplifted intermediate vacuum, and thus sets a minimum value of $A$. With $\max b=1$, matching close to the maximum of $b$ with a small scalar gradient suggests $V_m\simeq3\bp^2H_\mathrm{DW}^2$.  For an ideal thin wall separating two Minkowski regions, the junction condition gives $H_\mathrm{DW}=\sigma/(4\bp^2)$ when $b=1$ at the wall~\cite{Cvetic:1996vr}.
Estimating the tension in flat spacetime, we arrive at
\begin{equation}
 \sigma(A)
 \simeq\int_{\varphi_i}^{\varphi_\omega}\sqrt{2V(\varphi;A)}\,d\varphi\,,
 \qquad \textrm{with} \qquad
 V(\varphi_m;A)\simeq\frac{3\sigma^2(A)}{16\bp^2}\,,
 \label{eq:ds3-critical-estimate}
\end{equation}
which yields $A\simeq6.236$. The numerically computed critical value, $A_c\simeq6.214$, is very close to this estimate. For $A<A_c$, the solutions integrated from the two horizons do not match, while for $A\geq A_c$  connecting solutions exist.

The critical profile is shown in Fig.~\ref{fig:3v-ds3-critical}. Outside the range shown in the left panel, the field continues to rise slowly and reaches $\varphi_h/\bp\approx0.664$ at the right horizon $r_+$, close to but distinct from the exact vacuum value $\varphi_\omega/\bp\approx0.673$. By contrast, the field at the left horizon lies extremely close to $\varphi=0$, corresponding to the vacuum at $\tau=i$.  In the vacuum limit, $\varphi'=V=0$, eqs.~\eqref{eq:ds3-warp} and \eqref{eq:ds3-constraint} give $b''=0$ and $b'^2=H_\mathrm{DW}^2$.  A Minkowski region thus has a linear warp factor in dS$_3$ slicing, whereas it has constant $b$ for $H_\mathrm{DW}=0$.

\begin{figure}[t!]
\centering
\includegraphics[width=0.6\textwidth]{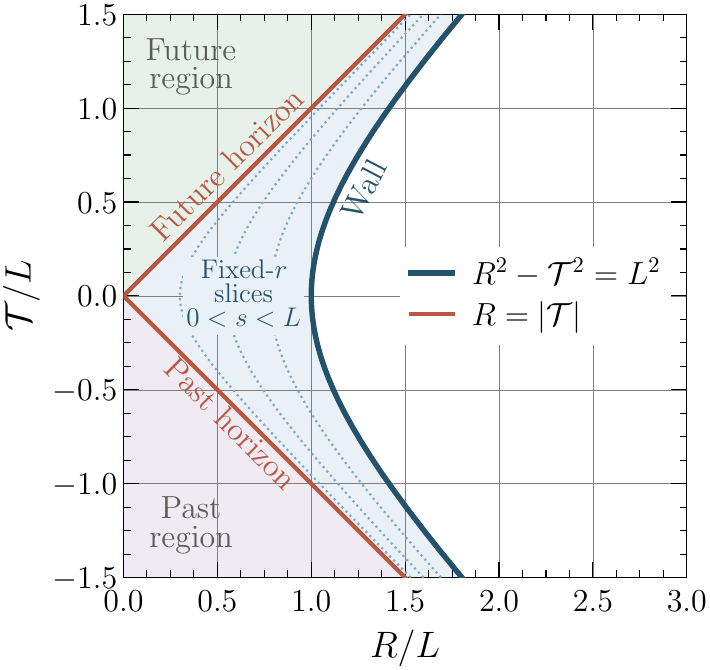}
\caption{Spacetime diagram of one side of an ideal spherical dS wall in the thin-wall, flat-bulk limit, using the global spherical extension of its world-volume and suppressing the angular directions.  The areal radius $R/L$ runs horizontally and time $\mathcal{T}/L$ vertically, with equal axis scales.  The blue curve is the wall and the red lines are the past and future horizons of the transverse chart.  Dotted curves are fixed-$r$ slices in the blue bulk region. }
\label{fig:3v-ds3-spacetime}
\end{figure}
In the ideal thin-wall, flat-bulk limit,
Fig.~\ref{fig:3v-ds3-spacetime}
illustrates the world-volume of a spherical wall in global coordinates with spherical spatial slices.  With $b=1$ at the wall and $L=H_\mathrm{DW}^{-1}$, the wall trajectory in inertial time $\mathcal{T}$ and areal radius $R$ is
\begin{equation}
 R=L\cosh(t_\mathrm{p}/L)\,,\qquad
 \mathcal{T}=L\sinh(t_\mathrm{p}/L)\,,\qquad
 R^2-\mathcal{T}^2=L^2\,,
\end{equation}
where $t_\mathrm{p}$ is the proper time of observers at fixed angular positions on the wall.  The thick blue curve in Fig.~\ref{fig:3v-ds3-spacetime} thus represents the projection of the spherical wall world-volume onto the $(\mathcal{T},R)$ plane.  Each point in the plot represents a two-sphere of area $4\pi R^2$ after restoring the angular directions.
Dotted curves are fixed-$r$ slices satisfying $R^2-\mathcal{T}^2=s^2$, where $0<s<L$ is the proper distance from the horizon.  As $s\to0$, this family of curves approaches the past and future horizons denoted by the red lines $R=|\mathcal{T}|$.

In the inertial coordinates of Fig.~\ref{fig:3v-ds3-spacetime}, the wall radius $R(\mathcal{T})=\sqrt{L^2+\mathcal{T}^2}$ decreases for $\mathcal{T}<0$, reaches its minimum $R=L$ at $\mathcal{T}=0$, and then increases for $\mathcal{T}>0$.  This does not contradict the continuous expansion in eq.~\eqref{eq:ds3-metric}: the planar expanding coordinates cover only a patch of the global world-volume and use different spatial slices.  On constant-$t$ slices, the proper distance between observers at fixed $(x,y)$ grows as $e^{t/L}$, whereas $R(\mathcal{T})$ describes the spherical wall on equal-time slices of the external inertial frame. This isolated spherical wall is the flat-space limit of the closed walls  that will be considered in section~\ref{subsec:PBHs}.

\section{Cosmological implications}
\label{sec:cosmo}
%
In this section, we explore the cosmological implications of the wall solutions in the $(m,n)=(2,3)$ case which we discussed in section~\ref{subsec:biased-DW}, focusing on two regimes of the same model. For $\Lambda_K\ll\bp$, the field excursion between $i$ and $\omega$ is far below $\bp$, so gravitational effects on the walls are negligible and the global SUSY description applies. Uplifting the intermediate vacuum by a dilaton bias then motivates a two-stage annihilation of the wall network once an additional bias is introduced, whose GW signals we compute in section~\ref{subsec:GWs}. For $\Lambda_K=\bp$, i.e., in supergravity, the excursion is of order $\bp$ and the self-gravity of closed walls becomes essential for PBH formation, which we study in section~\ref{subsec:PBHs}.
\subsection{Gravitational waves}
\label{subsec:GWs}
%
We neglect any initial statistical imbalance in the volume fractions occupied by the different vacua, commonly referred to as population bias~\cite{Coulson:1995nv,Larsson:1996sp,Correia:2014kqa,Correia:2018tty,Krajewski:2021jje,Gonzalez:2022mcx,Kitajima:2023kzu,Barbini:2026edx}.\footnote{It would be worthwhile to investigate how the intrinsic asymmetry of the wall profiles considered here affects the network response to population bias~\cite{Krajewski:2021jje}. Initial long-range correlations may make the network more resistant to population bias~\cite{Gonzalez:2022mcx,Kitajima:2023kzu}. In addition, asymmetric wall profiles may also exhibit a rocket effect~\cite{Vilhena:2026dbg}, namely, unequal scalar masses in the neighbouring vacua lead to asymmetric scalar radiation and recoil, providing a dynamical bias even for degenerate vacua. A more accurate description of the evolution of our wall network requires dedicated lattice simulations 
that go beyond the scope of the present study.} We focus instead on wall annihilation driven by potential bias, namely, differences in vacuum energy. The dilaton term discussed in section~\ref{subsec:biased-DW} uplifts the intermediate vacuum $\tau_0^{(2,3)}$, causing the intermediate domains to shrink. The $i|\tau_0^{(2,3)}$ and $\tau_0^{(2,3)}|\omega$ walls bounding these domains can merge into composite walls connecting $i$ and $\omega$. An additional independent bias term lifts the degeneracy between these two outer vacua,\footnote{Here we simply treat this bias as an \textit{ad hoc} term, though such a bias can arise from a modular-invariant function, e.g., a term $\propto\abs{J(\tau)}^2$, since $J(i)=1$ and $J(\omega)=0$.} causing the subsequent collapse of the surviving $i|\omega$ walls. The two stages emit GWs with different peak frequencies and amplitudes.

We define $V_{{\rm bias},1}$ as the uplift scale generated by the dilaton term in eq.~\eqref{eq:VASUSY}, and $V_{{\rm bias},2}$ as the energy difference between the two outer vacua: 
\begin{align}
 V_{{\rm bias},1}
 &\equiv\frac{A\Lambda_W^6}{\bp^2}\abs{\mathcal{H}(\tau_0^{(2,3)})}^2>0\,, \\
 V_{{\rm bias},2}
 &=\abs{V(i)-V(\omega)}\,.
\end{align}
We use the dilaton uplift scale as a representative first-stage bias. Note that the additional bias term can modify the individual energy differences across the two elementary walls.

In the unbiased BPS limit, $W(i)=W(\omega)=0$, so eq.~\eqref{eq:global-BPS-tension} indicates that the tensions of the $i|\tau_0^{(2,3)}$ and $\tau_0^{(2,3)}|\omega$ walls are both $2|W(\tau_0^{(2,3)})|$. In the small bias case, we take $\sigma_1 = \sigma_{i|\tau_0^{(2,3)}} = \sigma_{\tau_0^{(2,3)}|\omega} = 2|W(\tau_0^{(2,3)})|$ as the representative tension at the first stage. A direct numerical integration $\sigma=\int d\varphi\,\sqrt{2V(\varphi;A)}$ over the relevant field intervals shows that
$\sigma_{i|\tau_0^{(2,3)}}\approx\sigma_{\tau_0^{(2,3)}|\omega}$ is a good approximation over a wide
range of $A$, while the estimate
$\sigma_1\approx2|W(\tau_0^{(2,3)})|$ carries an uncertainty of at most about $10\%$ for
$A\lesssim28/k_W$.
The second-stage tension is approximately the sum of the two elementary tensions:
\begin{equation}
 \sigma_2\simeq\sigma_{i|\tau_0^{(2,3)}}+\sigma_{\tau_0^{(2,3)}|\omega}
 \simeq2\sigma_1\,.
\end{equation}

During radiation domination, a scaling wall network annihilates when the bias pressure and the tension pressure balance, at $t_{\rm ann}\simeq C_{\rm ann}\mathcal{S}\sigma/V_{\rm bias}$ with $C_{\rm ann}$ being an annihilation constant~\cite{Saikawa:2017hiv}. Using $\sigma_2\simeq2\sigma_1$ and the same $C_{\rm ann}$ and $\mathcal{S}$ for both stages, $V_{{\rm bias},2}/V_{{\rm bias},1}\lesssim2$ corresponds to $t_{{\rm ann},1}\lesssim t_{{\rm ann},2}$, i.e., the $i|\tau_0^{(2,3)}$ and $\tau_0^{(2,3)}|\omega$ walls annihilate first, with the two annihilation times becoming comparable as the bias ratio approaches $2$. The corresponding annihilation temperature $T_{\rm ann} \equiv T(t_{\rm ann})$ is given by
\begin{equation}
 T_{\rm ann}\simeq
 \left(\frac{90}{\pi^2g_*(T_{\rm ann})}\right)^{1/4}
 \left(\frac{\bp}{2t_{\rm ann}}\right)^{1/2}\,.
\end{equation}
The GW spectrum is $\Omega_{\rm GW}(t,f)\equiv\rho_c(t)^{-1}d\rho_{\rm GW}(t)/d\ln f$, where $\rho_c(t)=3\bp^2H^2(t)$. We denote the present-day peak frequency and amplitude by $f_p$ and $\Omega_p h^2\equiv h^2\Omega_{\rm GW}(t_0,f_p)$, with $h=H_0/(100\,{\rm km}\,{\rm s}^{-1}\,{\rm Mpc}^{-1})$. We approximate each stage by a scaling $Z_2$ wall network, for which the peak spectral energy density at annihilation is estimated as~\cite{Hiramatsu:2013qaa,Saikawa:2017hiv}
\begin{equation}
 \left.\frac{d\rho_{\rm GW}}{d\ln f}\right|_{t_{\rm ann},\,f_{p,{\rm ann}}}
 \simeq\frac{\tilde\epsilon_\mathrm{GW}\mathcal{S}^2\sigma^2}{8\pi\bp^2}\,,
\end{equation}
where $f_{p,{\rm ann}}$ is the peak frequency at emission and $\tilde\epsilon_\mathrm{GW}$ is the peak GW efficiency. In the scaling regime, the characteristic length of the wall network is of order the Hubble radius, so we take $f_{p,{\rm ann}}\simeq H(t_{\rm ann})$. The peak frequency today is then $f_p=[a(t_{\rm ann})/a(t_0)]f_{p,{\rm ann}}$. Using $H(t_{\rm ann})\simeq1/(2t_{\rm ann})$ and comoving entropy conservation, we obtain the following estimates~\cite{Saikawa:2017hiv,King:2024lki}.
\begin{align}
 T_{\rm ann}
 &\simeq9.46\times10^{17}\,{\rm GeV}\,
 C_{\rm ann}^{-1/2}\mathcal{S}^{-1/2}
 \left(\frac{g_*(T_{\rm ann})}{100}\right)^{-1/4}
 \left(\frac{\sigma}{\bp^3}\right)^{-1/2}
 \left(\frac{V_{\rm bias}}{\bp^4}\right)^{1/2}\,,\\
 f_p
 &\simeq1.53\times10^{11}\,{\rm Hz}\,
 C_{\rm ann}^{-1/2}\mathcal{S}^{-1/2}
 \left(\frac{g_*(T_{\rm ann})}{100}\right)^{-1/12}
 \left(\frac{\sigma}{\bp^3}\right)^{-1/2}
 \left(\frac{V_{\rm bias}}{\bp^4}\right)^{1/2}\,,
 \label{eq:gw-peak-frequency}\\
 \Omega_p h^2
 &\simeq8.63\times10^{-7}\tilde\epsilon_\mathrm{GW}\mathcal{S}^4 C_{\rm ann}^2
 \left(\frac{g_*(T_{\rm ann})}{100}\right)^{-1/3}
 \left(\frac{\sigma}{\bp^3}\right)^4
 \left(\frac{V_{\rm bias}}{\bp^4}\right)^{-2}\,,
 \label{eq:gw-peak-amplitude}
\end{align}
where we have assumed $g_{*s}(T_{\rm ann})\simeq g_*(T_{\rm ann})$, with $g_*$ and $g_{*s}$ being the effective energy and entropy degrees of freedom, respectively.
The numerical coefficients incorporate the present-day value $g_{*s0}=3.91$~\cite{Saikawa:2017hiv}. For both stages, we take $\mathcal{S}=0.8$ and $\tilde\epsilon_\mathrm{GW}=0.7$ from the $Z_2$ wall simulations of Ref.~\cite{Hiramatsu:2013qaa}. We adopt $C_{\rm ann}=2$ as a benchmark annihilation constant.

Since $\sigma_1^2$ and $V_{{\rm bias},1}$ depend on $\Lambda_W$ in the same way, eq.~\eqref{eq:gw-peak-amplitude} gives a first-stage amplitude fixed by $A$ alone,
\begin{equation}
 \Omega_{p,1}h^2\simeq1.6\times10^{-5}A^{-2}
 \left(\frac{g_1}{100}\right)^{-1/3}\,,
\end{equation}
so a larger $A$ makes the first stage weaker, and also earlier since $t_{{\rm ann},1}\propto\sigma_1/V_{{\rm bias},1}\propto A^{-1}$. The amplitude of GWs produced at the second stage, however, is set by the second bias
$V_{{\rm bias},2}$ independent of $A$. With $g_k\equiv g_*(T_{{\rm ann},k})$ and $\mathcal{P}_k\equiv\Omega_{p,k}h^2$ for $k=1,2$, eqs.~\eqref{eq:gw-peak-frequency} and \eqref{eq:gw-peak-amplitude} yield
\begin{align}
 \mathcal{R}\equiv\frac{f_{p,1}}{f_{p,2}}
 &\simeq\left(\frac{g_2}{g_1}\right)^{1/12}
 \left(\frac{2V_{{\rm bias},1}}{V_{{\rm bias},2}}\right)^{1/2}>1\,,
 \nonumber\\
 \frac{\mathcal{P}_1}{\mathcal{P}_2}
 &\simeq\frac{1}{16}\left(\frac{g_2}{g_1}\right)^{1/3}
 \left(\frac{V_{{\rm bias},2}}{V_{{\rm bias},1}}\right)^2
 \simeq\frac{1}{4}\left(\frac{g_2}{g_1}\right)^{2/3}\mathcal{R}^{-4}\,.
\end{align}
Therefore, the total signal is dominated by the later annihilation of the composite $i|\omega$ walls. For $\mathcal{R}\simeq1$ the two peak amplitudes are of the same order, while a large frequency separation suppresses the earlier peak as $\mathcal{R}^{-4}$. For $g_1\simeq g_2$ and $\mathcal{R}=10$, the peak-amplitude ratio is $2.5\times10^{-5}$. 

\begin{table}[t!]
\centering
\renewcommand{\arraystretch}{1.25}
\begin{tabular}{@{}p{0.17\textwidth}p{0.20\textwidth}p{0.22\textwidth}p{0.23\textwidth}@{}}
\toprule
Benchmark & $A$ & $\Lambda_W/\bp$ & $V_{{\rm bias},2}/V_{{\rm bias},1}$ \\
\midrule
BK1 & $10^3$ & $2.5\times10^{-14}$ & $1.4$ \\
BK2 & $2.5\times10^4$ & $3\times10^{-10}$ & $2\times10^{-2}$ \\
BK3 & $2.5\times10^6$ & $2.5\times10^{-8}$ & $2\times10^{-4}$ \\
BK4 & $2\times10^2$ & $4\times10^{-3}$ & $1.4$ \\
\bottomrule
\end{tabular}
\caption{Parameters of the four GW benchmarks shown in Fig.~\ref{fig:gw-two-stage}. As the GW estimates do not depend on $\Lambda_K$, here $A$ is the dilaton parameter not rescaled by $3/k_W$ as in Figs.~\ref{fig:potentialA} and \ref{fig:3v-biased-profile}.}
\label{tab:BKs}
\end{table}

\begin{figure}[t!]
\centering
\includegraphics[width=0.81\textwidth]{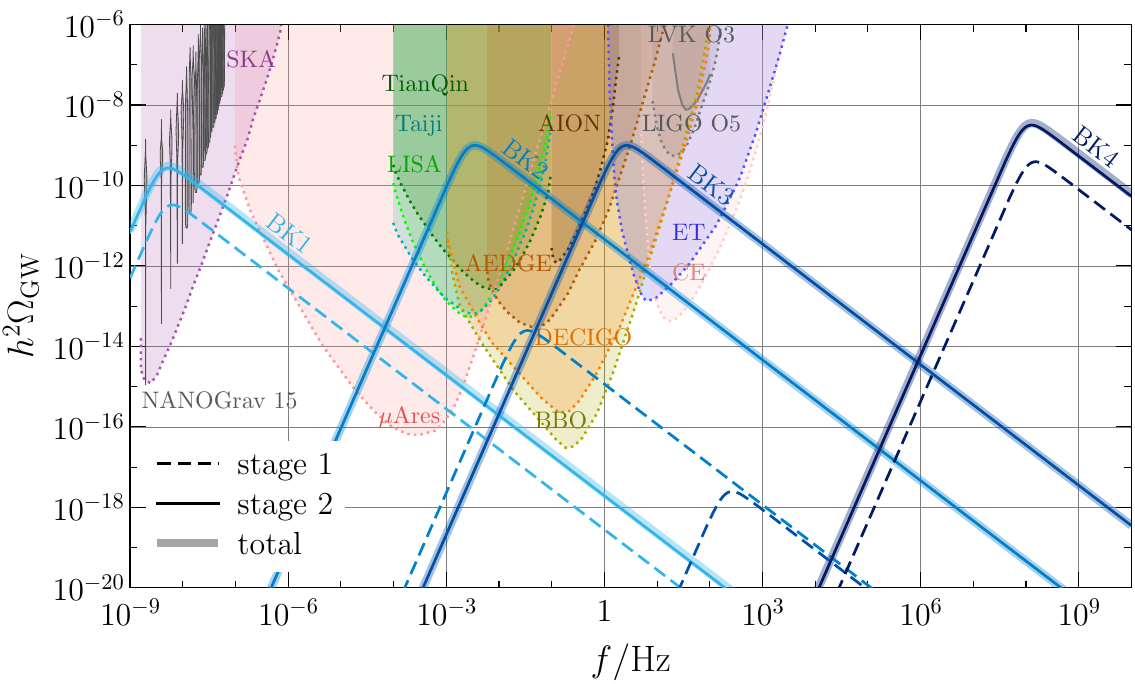}
\caption{GW spectra of the two stages for the four benchmarks BK1--4 from Table~\ref{tab:BKs}, corresponding to $\mathcal{R}\simeq1.2$, $10$, $100$ and $1.2$. Dashed and thin solid curves are the first and second stages, and the wide bands their sum. The shaded regions are the power-law-integrated projected sensitivities of SKA~\cite{Janssen:2014dka}, $\mu$Ares~\cite{Sesana:2019vho}, LISA~\cite{LISA:2017pwj}, Taiji~\cite{Ruan:2018tsw}, TianQin~\cite{TianQin:2015yph}, DECIGO~\cite{Kawamura:2020pcg}, BBO~\cite{Corbin:2005ny}, AEDGE~\cite{AEDGE:2019nxb}, AION km~\cite{Badurina:2019hst}, ET~\cite{Punturo:2010zz}, CE~\cite{Reitze:2019iox} and LIGO O5~\cite{LIGOScientific:2014pky}, and the region excluded by LVK O3~\cite{KAGRA:2021kbb}, with the curves adopted from Ref.~\cite{King:2024lki}. The grey violins are the NANOGrav 15-year free-spectrum posteriors~\cite{NANOGrav:2023gor}.}
\label{fig:gw-two-stage}
\end{figure}

To assess whether the first-stage peak remains visible in the total spectrum, we adopt the smooth broken power-law parameterisation of Ref.~\cite{King:2024lki}:
\begin{equation}
 h^2\Omega_{\rm GW}(f)\simeq
 \sum_{k=1}^{2}h^2\Omega_{p,k}\,
 \frac{4}{x_k^{-3}+3x_k}\,,
 \qquad x_k\equiv\frac{f}{f_{p,k}}\,.
\end{equation}
Within the present approximations, two-stage annihilation does not generally produce two clearly distinguishable peaks  (see also Ref.~\cite{Fu:2025qhf}). When the peak frequencies are close, the two peaks overlap. When they are widely separated, the first-stage peak lies well below the high-frequency tail of the second-stage spectrum. Fig.~\ref{fig:gw-two-stage} shows the resulting spectra for four benchmarks with $\sigma_1=2\Lambda_W^3|\mathcal{H}(\tau_0^{(2,3)})|$, $\sigma_2\simeq2\sigma_1$ and $V_{{\rm bias},1}=A\Lambda_W^6|\mathcal{H}(\tau_0^{(2,3)})|^2/\bp^2$ from eq.~\eqref{eq:VASUSY}. 
The numerical values of the benchmark parameters are listed in Table~\ref{tab:BKs}.

BK1 has a dominant second-stage peak at $f_{p,2}\simeq5.4\times10^{-9}$~Hz with $\Omega_{p,2}h^2\simeq2.7\times10^{-10}$, placing it in the frequency range probed by pulsar timing arrays. Its high-frequency tail also reaches the projected sensitivity of $\mu$Ares. In this benchmark, we choose $V_{{\rm bias},2}/V_{{\rm bias},1}=1.4$, hence the two annihilation times are close and treating the two stages independently is only an illustrative approximation.

BK2 and BK3 have comparable dominant peak amplitudes, $\Omega_{p,2}h^2\simeq10^{-9}$, at $f_{p,2}\simeq3.5\times10^{-3}$~Hz and $2.7$~Hz, respectively. The BK2 peak lies in the sensitive band of LISA, Taiji and TianQin, and its high-frequency tail extends into the bands of DECIGO, BBO and AEDGE. For BK3, the low-frequency side of the dominant peak reaches the projected sensitivities of these decihertz experiments, while the high-frequency tail lies above the projected ET and CE sensitivities. It remains below the displayed LIGO O5 sensitivity and the LVK O3 limit. Experiments in different frequency bands can therefore jointly probe the GW spectra predicted in our model.

We also show a high-frequency GW benchmark (BK4). With $\Lambda_W=4\times10^{-3}\bp\simeq10^{16}$~GeV, it gives $f_{p,2}\simeq1.3\times10^{8}$~Hz and $f_{p,1}\simeq1.5\times10^{8}$~Hz, with $T_{{\rm ann},1}\simeq10^{15}$~GeV. This is close to the highest frequency attainable, since $T_{{\rm ann},1}$ cannot exceed the reheating temperature, which is bounded by $T_\mathrm{RH}\lesssim6\times10^{15}$~GeV even for instantaneous reheating, given the upper bound $r<0.036$ on the tensor-to-scalar ratio~\cite{Planck:2018jri,BICEP:2021xfz}. Several detector concepts target the MHz--GHz band, for example optically levitated sensors, bulk acoustic wave devices, microwave cavities and axion haloscopes, and graviton--magnon resonance~\cite{Aggarwal:2025noe}. Their sensitivities to a stochastic background, however, mostly correspond to $h^2\Omega_{\rm GW}\gtrsim1$ and remain above the bound from big bang nucleosynthesis (BBN) and the cosmic microwave background (CMB), $h^2\Omega_{\rm GW}\lesssim10^{-6}$~\cite{Aggarwal:2025noe,Strumia:2025dfn}. We therefore do not show these sensitivity curves in Fig.~\ref{fig:gw-two-stage}.

The scale $\Lambda_W$ also sets the SUSY-breaking scale in the uplifted vacuum $\tau_0^{(2,3)}$, where the gravitino mass is $m_{3/2}\simeq\Lambda_W^3/(4\bp^2)$, so that $V_{{\rm bias},1}\simeq A\,m_{3/2}^2\bp^2$.
Even in the presence of the dilaton contribution, $W=0$ at $\tau=i$ and $\tau=\omega$. Therefore, the gravitino mass in the final vacuum selected by the second bias should be determined by an additional SUSY-breaking sector, which we leave unspecified.

\subsection{Primordial black holes}
\label{subsec:PBHs}
%
The gravitational evolution of closed domain walls can lead to the formation of PBHs through the collapse of biased walls~\cite{Ferrer:2018uiu,Gelmini:2022nim,Gelmini:2023ngs,Gouttenoire:2023ftk,Gouttenoire:2023gbn,Ferreira:2024eru,Gouttenoire:2025ofv,Ning:2026nfs}, or through the evolution of closed walls with strong self-gravity~\cite{Ipser:1983db,Garriga:2015fdk,Deng:2016vzb,Ge:2019ihf,Liu:2019lul,Dunsky:2024zdo,Kitajima:2025shn}. For modular domain walls in supergravity, the field excursion between $i$ and $\omega$ is of order $\bp$, making the latter mechanism particularly relevant. Here we focus on the dS$_3$ wall solutions obtained for $(m,n)=(2,3)$ in section~\ref{subsec:biased-sugra-DW}.\footnote{PBH formation driven by the self-gravity of closed walls typically requires the vacua on the two sides of the wall to be degenerate and physically distinct. The $(m,n)=(2,3)$ case satisfies both conditions for any $A$. In the $(m,n)=(0,3)$ case, $i$ and $\omega$ become approximately degenerate for $A\simeq3$, and a similar mechanism can be realised. However, for $A\neq3$ the volume pressure would drive the dynamics.} Unlike the equal initial vacuum populations assumed in section~\ref{subsec:GWs}, here we assume that the $\omega$ vacuum initially occupies a small volume fraction in isolated islands in the radiation-dominated universe, separated from the surrounding $i$ vacuum by intermediate layers of the $\tau_*^{(2,3)}$ vacuum. The vacua $i$ and $\omega$ remain degenerate, so there is no volume pressure driving the collapse of the entire $\omega$ region. 

We assume spherical symmetry and model the walls as thin shells of tension $\sigma$.\footnote{We assume that the $\tau_*^{(2,3)}$ layer has been squeezed into the core of the composite wall before the island enters the Hubble radius, so that its boundary can be described by a single wall of tension $\sigma$.} We define the time scale $t_\sigma\equiv 4\bp^2/\sigma=(2\pi G\sigma)^{-1}$ with $G\equiv(8\pi\bp^2)^{-1}$ the gravitational constant, which characterises when the self-gravity of a closed wall begins to compete with the cosmological expansion~\cite{Garriga:2015fdk,Deng:2016vzb}. In the thin-shell limit, $t_\sigma = H_\mathrm{DW}^{-1}$. For an initial areal radius $R_i\geq2t_i$, the horizon-crossing time defined by the unperturbed radiation-dominated expansion is $t_H\equiv R_i^2/(4t_i)$. The mass contained in a Hubble horizon is
\begin{equation}
 M_H(t)\equiv\frac{4\pi}{3}\rho_c(t)(2t)^3=\frac{t}{G}\,,
 \label{eq:pbh-hubble-mass}
\end{equation}
where $\rho_c(t)=3/(32\pi Gt^2)$ in the radiation-dominated background is used in the last step. The characteristic PBH mass scale at $t_{\sigma}$ is thus $M_*\equiv M_H(t_\sigma)=32\pi\bp^4/\sigma$. Writing $\sigma=\hat\sigma\,\Lambda_W^3$, with $\hat\sigma$ the dimensionless wall tension, we can parameterise $M_*$ as
\begin{equation}
 M_*=\frac{32\pi}{\hat\sigma}\frac{\bp^4}{\Lambda_W^3}
 \simeq3.34\times10^{21}\,\mathrm{g}\,\left(\frac{1.87}{\hat\sigma}\right)\left(\frac{10^{10}\,\mathrm{GeV}}{\Lambda_W}\right)^3\,,
 \label{eq:pbh-mass-scale}
\end{equation}
where the reference value $\hat\sigma=1.87$ corresponds to the flat-space wall profile of the biased supergravity potential in eq.~\eqref{eq:VASUGRA} at $A=13$. We adopt $A=13$ throughout the PBH calculations: it lies above $A_c$, so that a connected dS$_3$ wall solution exists, and the wall is thin enough to leave some space for satisfying the initial thin-wall and no-throat conditions specified in appendix~\ref{app:pbh-evolution}. The scale $M_*$ is set mainly by $\Lambda_W$, while its dependence on $A$ enters through the relatively weak variation of $\hat\sigma$.

To describe the geometry of a closed wall, we introduce the Misner--Sharp mass\footnote{The Misner--Sharp mass measures the gravitational mass associated with a sphere of radius $R$. In the appropriate Newtonian limit, it recovers the ordinary enclosed mass at leading order and includes kinetic and gravitational potential energies at the next order~\cite{Hayward:1994bu}. In the homogeneous, spatially flat Friedmann--Robertson--Walker (FRW) background, $M_\mathrm{MS}=4\pi\rho_c R^3/3$, which reduces to $M_H$ in eq.~\eqref{eq:pbh-hubble-mass} at $R=2t$.} $M_\mathrm{MS}$ enclosed by a sphere of areal radius $R$ as~\cite{Misner:1964je}
\begin{equation}
 1-\frac{2GM_\mathrm{MS}}{R}\equiv-g^{\mu\nu}\partial_\mu R\,\partial_\nu R\,.
\end{equation}
We use $\Gamma\equiv dR/dr$ to denote the slope of $R$ with respect to the proper radial distance $r$ from the centre to the exterior on a spatial slice. For a shell initially at rest relative to the slice, the junction condition reads~\cite{Israel:1966rt}
\begin{equation}
 \Gamma_\mathrm{out}-\Gamma_\mathrm{in}=-4\pi G\sigma R_i=-\frac{2R_i}{t_\sigma}\,,
 \label{eq:pbh-shell-junction}
\end{equation}
where ``out'' and ``in'' denote the exterior and interior sides of the wall, respectively. If $\Gamma$ becomes negative outside the wall, an observer would find that $R$ decreases before reaching a minimum and then increases again when moving radially outwards along the spatial slice, leading to the formation of a wormhole throat. 

The ratio $\chi\equiv t_H/t_\sigma$ controls whether a wormhole throat develops~\cite{Garriga:2015fdk,Deng:2016vzb}. In the subcritical regime $\chi\ll1$, the wall enters the Hubble radius and shrinks under its tension before its self-gravity becomes dominant, potentially forming a PBH through direct collapse. In the supercritical regime $\chi\gg1$, however, strong self-gravity allows the wall to develop a wormhole connecting its interior to the surrounding universe, with a PBH forming at the exterior mouth. Note that the above descriptions should be understood as two limits, and the critical value of $\chi$ for throat formation also depends on the initial conditions.
 
For $A=13$, the proper thickness $\delta_{90}$ containing $90\%$ of the wall energy satisfies $\delta_{90}/t_\sigma\simeq0.073$. We assume that the wall has already formed at $t_i$ and choose initial configurations with $R_i\geq2t_i$, a wall thickness small compared with the initial Hubble radius, and no initial wormhole throat. These requirements can be satisfied by taking $\beta\equiv t_i/t_\sigma=0.28$ and $\chi=0.28$--$0.32$. We then numerically solve the spherically symmetric Einstein equations coupled to a radiation fluid and an auxiliary scalar field that provides a smooth wall with the same tension $\sigma$. The numerical implementation is detailed in appendix~\ref{app:pbh-evolution}.

\begin{figure}[t!]
\centering
\includegraphics[width=0.9\textwidth]{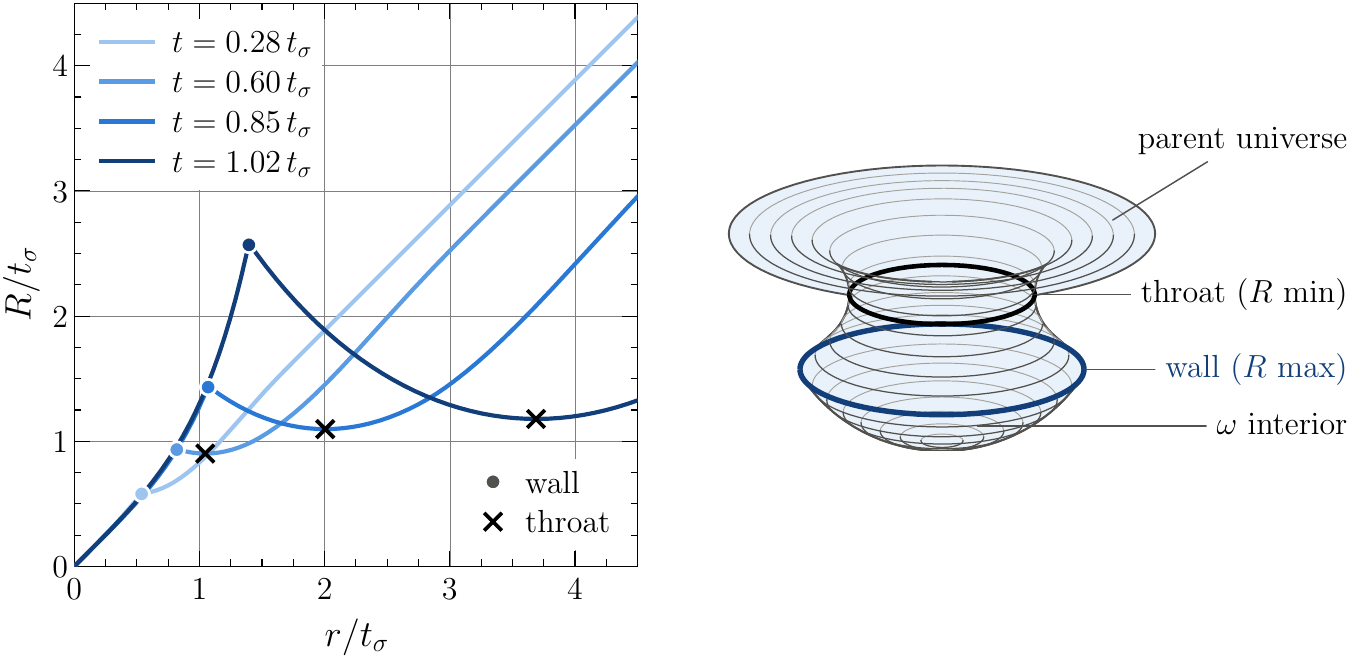}
\caption{Formation of a wormhole throat for $\chi=0.30$. The \textit{left panel} shows the areal radius $R$ against proper radial distance $r$ on the spatial slices, labelled by the cosmic time $t$ in the unperturbed exterior. Dots mark the wall and crosses mark the throat. The \textit{right panel} schematically illustrates the $\omega$ interior, the wall and the throat connecting to the parent universe.}
\label{fig:pbh-geometry-throat}
\end{figure}

The left panel of Fig.~\ref{fig:pbh-geometry-throat} shows the spatial geometry for $\chi=0.30$. Initially, $R$ increases monotonically outwards. By $t=0.60\,t_\sigma$, a local minimum of $R$ has developed outside the wall, showing that a throat can form for $\chi<1$ with these initial conditions. The right panel schematically illustrates the resulting structure.

We define $\mathcal V\equiv dR/dt_\mathrm{p}$, where $t_\mathrm{p}$ is the proper time of observers moving orthogonally to the spatial slice. At $t=0.60\,t_\sigma$, $\mathcal V_\mathrm{th}>0$ at the throat, whose areal radius we denote by $R_\mathrm{th}$. Both ingoing and outgoing spherical light fronts increase in area at the throat, which is therefore anti-trapped with $2GM_\mathrm{MS,th}/R_\mathrm{th}=1+\mathcal V_\mathrm{th}^2>1$ following from the Misner--Sharp relation. The wall continues to expand on the interior side of the throat, while the growth of $R_\mathrm{th}$ slows down. By $t\simeq1.02\,t_\sigma$, the areal radius of the wall reaches $R_\mathrm{w}\simeq2.6\,t_\sigma$, whereas the throat has $R_\mathrm{th}\simeq1.18\,t_\sigma$. As $\mathcal V_\mathrm{th}$ approaches zero, the areas of both ingoing and outgoing spherical light fronts become nearly stationary at the throat, with $R_\mathrm{th}\simeq2GM_\mathrm{MS,th}$. This stage precedes the formation of a black-hole apparent horizon on the parent-universe side, where outgoing light fronts have stationary area while ingoing ones contract. The outermost such horizon is first detected at $t_\mathrm{AH}\simeq1.08\,t_\sigma$, with $R_\mathrm{AH}=2GM_\mathrm{AH}^{(0)}\simeq1.19\,t_\sigma$, close to the throat radius shortly before the apparent horizon forms. The corresponding initial mass is $M_\mathrm{AH}^{(0)}\equiv M_\mathrm{AH}(t_\mathrm{AH})\simeq0.59M_*$. 

After formation, the PBH continues to accrete radiation, with its mass approaching an asymptotic value $M_\infty$. For large supercritical walls in a radiation-dominated universe, Ref.~\cite{Deng:2016vzb} finds that accretion roughly doubles the mass of the black hole at the exterior mouth of the wormhole. Our benchmark shares this throat-mediated formation mechanism and radiation background, motivating the use of the same factor as an estimate for $A=13$ and $\chi=0.28$--$0.32$, namely,
\begin{equation}
 M_\infty\sim2M_\mathrm{AH}^{(0)}\sim(1.1\!-\!1.3)M_*\,.
 \label{eq:pbh-final-mass}
\end{equation}
Observational constraints leave an asteroid-mass window $10^{17} \,\mathrm{g}\lesssim M_\infty \lesssim 10^{22}\,\mathrm{g}$, in which PBHs with a sufficiently narrow mass distribution can account for all of the dark matter~\cite{Montero-Camacho:2019jte,Smyth:2019whb}. Combining eq.~\eqref{eq:pbh-final-mass} with eq.~\eqref{eq:pbh-mass-scale}, we find that this window roughly corresponds to $7\times10^9\,\mathrm{GeV}\lesssim\Lambda_W\lesssim3\times10^{11}\,\mathrm{GeV}$ in our benchmark. Alternatively, ultralight PBHs that evaporate via Hawking radiation~\cite{Hawking:1975vcx} before BBN can also be cosmologically viable. Depending on their abundance and the thermal history, the upper mass scale is of order $10^8$--$10^9\,\mathrm{g}$~\cite{Carr:2009jm,Keith:2020jww,Domenech:2020ssp,Wu:2025ovd}, corresponding to $\Lambda_W\gtrsim10^{14}\,\mathrm{GeV}$. The resulting abundance depends on the initial number density and size distribution of the closed walls. We leave detailed calculations of radiation accretion and the PBH abundance to future work.

Before closing this subsection, we note that the initial configuration may also contain pockets of the uplifted $\tau_*^{(2,3)}$ vacuum surrounded by $i$, bounded by biased $i|\tau_*^{(2,3)}$ walls. The volume pressure favours their contraction, and smaller pockets close to the threshold for black-hole formation can produce lighter PBHs through direct collapse. The two types of walls thus offer the possibility of two mass components in the PBH population. A quantitative assessment of this possibility requires a dedicated study of both wall populations.

\section{Conclusions}
\label{sec:conclusions}
%
In this work, we have taken a closer look at the modular-invariant scalar potentials for the modulus $\tau$ motivated by gaugino condensation, and at the domain walls they give rise to. 
For the superpotential in eq.~\eqref{eq:W} with $\mathcal{H}(\tau) = (J(\tau)-1)^{m/2} J(\tau)^{n/3}$, we have classified the vacuum structure in terms of the non-negative integers $(m,n)$. 
In global SUSY, all minima lie on the unit arc. Depending on $(m,n)$, they include the fixed points $\tau=i$ and $\tau=\omega$, as well as an intermediate point $\tau_0^{(m,n)}$ at which $J$ takes the rational value $2n/(3m+2n)$, with three degenerate vacua arising for $m\geq2$ and $n\geq2$, see Fig.~\ref{fig:potential}. 
In supergravity, the number of SUSY stationary points on the unit arc remains the same. When the fixed points are SUSY vacua, they can be either Minkowski or AdS. Moreover, the intermediate vacuum is slightly shifted from its global SUSY position and becomes AdS.

We have distinguished between two kinds of domain walls. The first kind connects modular-inequivalent vacua within a single fundamental domain. We have numerically computed the corresponding BPS profiles in two representative cases, $(m,n)=(0,3)$ and $(m,n)=(2,3)$, featuring one and two types of elementary walls, see Figs.~\ref{fig:2v-profile} and \ref{fig:3v-profile}, respectively.
In supergravity, the elementary walls interpolate between a Minkowski vacuum and an AdS vacuum, with the difference in vacuum energies being balanced by a non-trivial warp factor. We have also shown that no static planar configuration exists in which a finite AdS region is bounded on both sides by walls connecting to asymptotically Minkowski regions.

The second kind connects modular images of a vacuum in different fundamental domains. Whether such walls can be BPS is governed by the multiplier system of $\mathcal{H}(\tau)$, which does not affect the scalar potential, but determines the values of the superpotential at the modular images. In global SUSY, we have found that elementary BPS walls of this kind exist only for $m=1$, in which case they are of the $\mS$ type and lie on the unit arc, and for $n=1$, in which case they are of the $\mS\mT$ type and cross the interior of the upper half-plane, see Table~\ref{tab:global-wall-classification}. Since modular symmetry is generally regarded as a gauge symmetry, such walls can end on strings and decay without a vacuum bias.

For walls between modular-inequivalent vacua, a stabilised dilaton sector contributes to the modulus potential a term proportional to $A\abs{\mathcal{H}}^2$, which acts as a bias. Interestingly, in the three-vacuum case $(m,n)=(2,3)$, this term uplifts the intermediate vacuum while leaving the two outer vacua, $\tau=i$ and $\tau=\omega$, degenerate, see the right panel of Fig.~\ref{fig:potentialA}. In global SUSY, this leads to non-BPS composite walls connecting $i$ and $\omega$, whose two constituents are well separated at small $A$ and merge as $A$ increases, see Fig.~\ref{fig:3v-biased-profile}. In supergravity, a static wall with a Minkowski world-volume connecting the two outer vacua is excluded. Instead, we have found composite $i|\tau_*^{(2,3)}|\omega$ walls with a dS$_3$ world-volume, which exist only for $A\geq A_c\simeq6.214$, see Fig.~\ref{fig:3v-ds3-critical}. 

We have then explored the cosmological implications of this three-vacuum scenario. In global SUSY, the dilaton bias causes the intermediate domains to shrink, so that the elementary walls merge into composite $i|\omega$ walls. The latter annihilate once an additional bias lifts the degeneracy between the two outer vacua. Both stages source a stochastic GW background. The peak amplitude of the first stage is fixed by $A$ alone, whereas the total signal is dominated by the later annihilation of the composite walls. Within the approximations adopted, the two-stage annihilation does not generally produce two clearly distinguishable peaks. Instead, either the two peaks overlap, or the earlier one lies below the high-frequency tail of the later one. The peak frequency is controlled by the gaugino condensation scale $\Lambda_W$. Our benchmarks presented in Fig.~\ref{fig:gw-two-stage} range from the nHz band probed by pulsar timing arrays, through the bands of future space-based and ground-based interferometers, up to $10^{8}$~Hz for $\Lambda_W \simeq 10^{16}$~GeV, 
corresponding to the upper limit on the reheating temperature.

In supergravity, the field excursion between $i$ and $\omega$ is of order $\bp$, and the self-gravity of closed walls becomes important.
We have numerically solved for the evolution of a closed modular domain wall for a benchmark with $A=13$. We have found that a wormhole throat develops outside the wall already for $\chi = t_H/t_\sigma < 1$, followed by the formation of a black-hole apparent horizon on the parent-universe side, see Fig.~\ref{fig:pbh-geometry-throat}. The resulting PBH mass is of order $M_* = 32\pi\bp^4/\sigma$, and hence is set mainly by $\Lambda_W$. In our benchmark, PBHs in the asteroid-mass window, where they can account for all of the dark matter, correspond to $7\times10^{9}~\mathrm{GeV} \lesssim \Lambda_W \lesssim 3\times10^{11}~\mathrm{GeV}$, while ultralight PBHs evaporating before BBN require $\Lambda_W \gtrsim 10^{14}$~GeV.

The present study can be extended in several directions. We have restricted ourselves to $P(J(\tau))=1$ and treated the dilaton contribution $A$ as a free parameter. It would be interesting to consider more general functions $\mathcal{H}(\tau)$, and to include the dynamics of the dilaton. The bias lifting the degeneracy between $i$ and $\omega$ has been introduced \textit{ad hoc}, and its origin deserves further investigation. A more accurate description of the evolution of the three-vacuum wall network, including the effects of the asymmetric wall profiles and of a possible population bias, requires dedicated lattice simulations. Likewise, a detailed computation of the PBH abundance involving the initial number density and size distribution of the closed walls is left for future work.
More generally, our results show that the rich vacuum structure of modular-invariant potentials can leave distinctive cosmological imprints, with GWs and PBHs providing complementary probes of the scale of gaugino condensation.

\section*{Acknowledgements}
%
The authors are funded by the European Union, NextGenerationEU, 
National Recovery and Resilience Plan 
(mission~4, component~2) 
under the project \textit{MODIPAC: Modular Invariance in Particle Physics and Cosmology} (CUP~C93C24004940006). X.W.'s research visit to Kavli IPMU, 
during which this work has been completed, was supported by the ASYMMETRY project,
funded by the European Union's Horizon Europe programme under the Marie Skłodowska-Curie Actions Staff Exchanges (Grant Agreement No.~101086085). We acknowledge the use of Claude (Anthropic) and Codex (OpenAI) 
for assistance with coding, producing figures, and editing parts of the text.
The authors directed, checked, and revised all outputs included in this work.

\appendix
\section{More on the shape of modular-invariant potentials}
\label{app:2D}
\begin{figure}[t!]
\centering
\includegraphics[width=\textwidth]{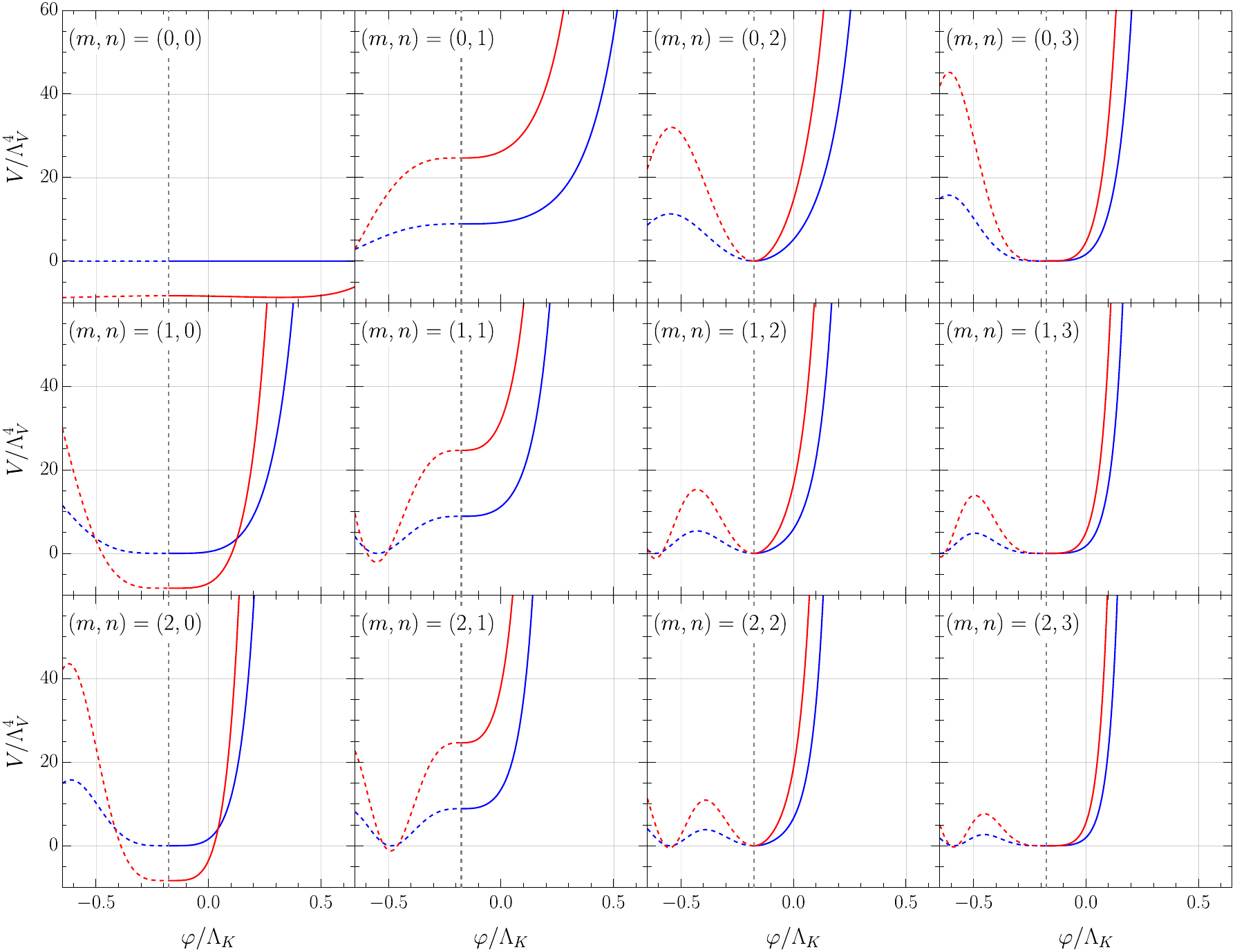}
\caption{Scalar potential $V(\varphi)$ in the global SUSY framework (\textit{blue}) and in supergravity (\textit{red}) normalised to $\Lambda_V^4$ 
along $\tau=-1/2+i y$, 
with $y = \exp(\sqrt{2/3}\,\varphi/\Lambda_K)$. 
The \textit{solid lines} correspond to $\sqrt3/2 \leq y \leq 1.7$ (values along the left boundary of the fundamental domain), while the \textit{dashed lines} 
to $1/1.7 \leq y \leq \sqrt3/2$ (values outside the fundamental domain). The two intervals are \textit{not} related by a modular transformation. 
The vertical \textit{grey dashed line} at $\varphi/ \Lambda_K \approx-0.176$ corresponds to $y=\sqrt3/2$, i.e., to $\tau=\omega$.
See text for further details.}
\label{fig:potentialleft}
\end{figure}

\begin{figure}[t!]
\centering
\includegraphics[width=\textwidth]{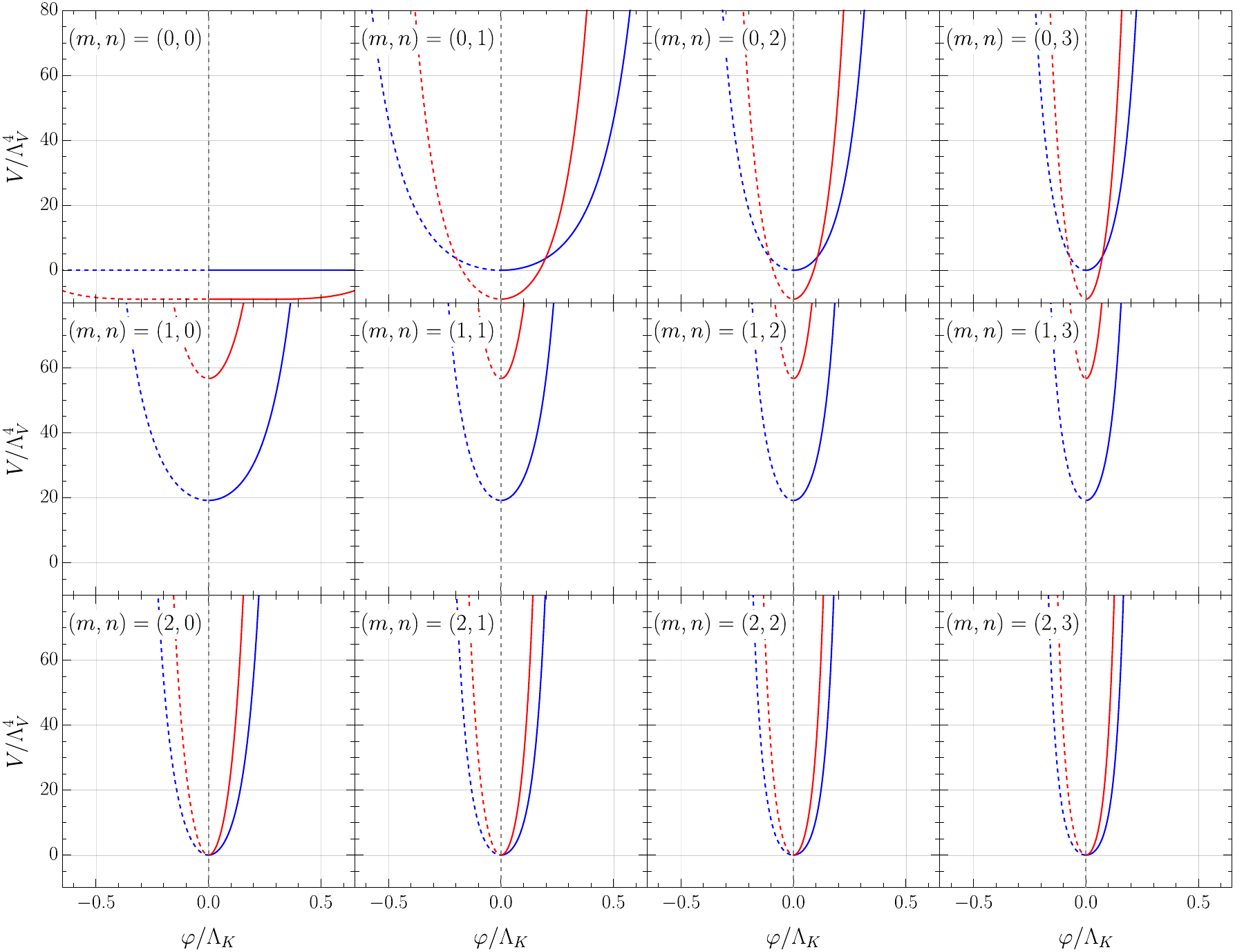}
\caption{Scalar potential $V(\varphi)$ in the global SUSY framework (\textit{blue}) and in supergravity (\textit{red}) normalised to $\Lambda_V^4$ 
along the imaginary axis, $\tau=i y$, 
with $y = \exp(\sqrt{2/3}\,\varphi/\Lambda_K)$. 
The \textit{solid lines} correspond to $1 \leq y \leq 1.7$ (values inside the fundamental domain), while the \textit{dashed lines} 
to $1/1.7 \leq y \leq 1$ (values outside the fundamental domain). The two intervals are related by the $\mS$ transformation. 
The vertical \textit{grey dashed line} at $\varphi =0$ corresponds to $y=1$, i.e., to $\tau=i$.
See text for further details.}
\label{fig:potentialim}
\end{figure}

%
In Fig.~\ref{fig:potentialleft}, we show the shape of the modular-invariant 
potentials for different $(m,n)$ along $\tau=-1/2+i y$ both in global SUSY and in supergravity. For $y \geq \sqrt3/2$, these values of $\tau$ correspond to 
the left boundary of the fundamental domain of the modular group.
In Fig.~\ref{fig:potentialim}, we display the potentials along the imaginary axis $\tau=i y$.
Along these directions in the moduli space, 
\begin{equation}
 \mathcal{L}_\mathrm{kin} = K_{\tau\btau} \partial_\mu\tau \partial^\mu\btau 
 = \frac{3\Lambda_K^2}{4} \frac{\partial_\mu y \partial^\mu y}{y^2}
 = \frac{1}{2} \partial_\mu\varphi \partial^\mu\varphi\,,
\end{equation}
with
\begin{equation}
 \varphi = \sqrt{\frac{3}{2}} \Lambda_K \ln y
\end{equation}
being the canonically normalised real scalar field.
The fixed points $\tau=\omega$ and $\tau=i$  correspond to
\begin{align}
 \tau &= \omega & \Leftrightarrow && y&=\frac{\sqrt3}{2} & \Leftrightarrow &&  \varphi &= \sqrt{\frac{3}{2}} \Lambda_K \ln\frac{\sqrt3}{2} \approx -0.176\,\Lambda_K\,, \\
 \tau &= i  & \Leftrightarrow && y&=1 &\Leftrightarrow &&  \varphi &= 0\,.
\end{align}
As can be seen from these figures, the potential grows 
very fast in the $y$-direction. 
In Fig.~\ref{fig:potentialleft}, the values of $\varphi$ on the left of the vertical grey dashed line corresponding to $y=\sqrt3/2$ ($\tau=\omega$) are not related to those on the right by a modular transformation, 
and hence the potential is not symmetric around this point. 
It can be checked that $\tau = -1/2 + i y$ with $0<y<\sqrt3/2$ 
can be mapped by a modular transformation to the unit arc.
In Fig.~\ref{fig:potentialim}, the values of $\varphi$ on the left of the vertical grey dashed line corresponding to $y=1$ ($\tau=i$) are related to those on the right by the $\mS$ transformation, resulting in $V(\varphi) = V(-\varphi)$, 
similarly to the potential along the unit arc, cf.~Fig.~\ref{fig:potential}.

\begin{figure}[t]
\centering
\includegraphics[width=\textwidth]{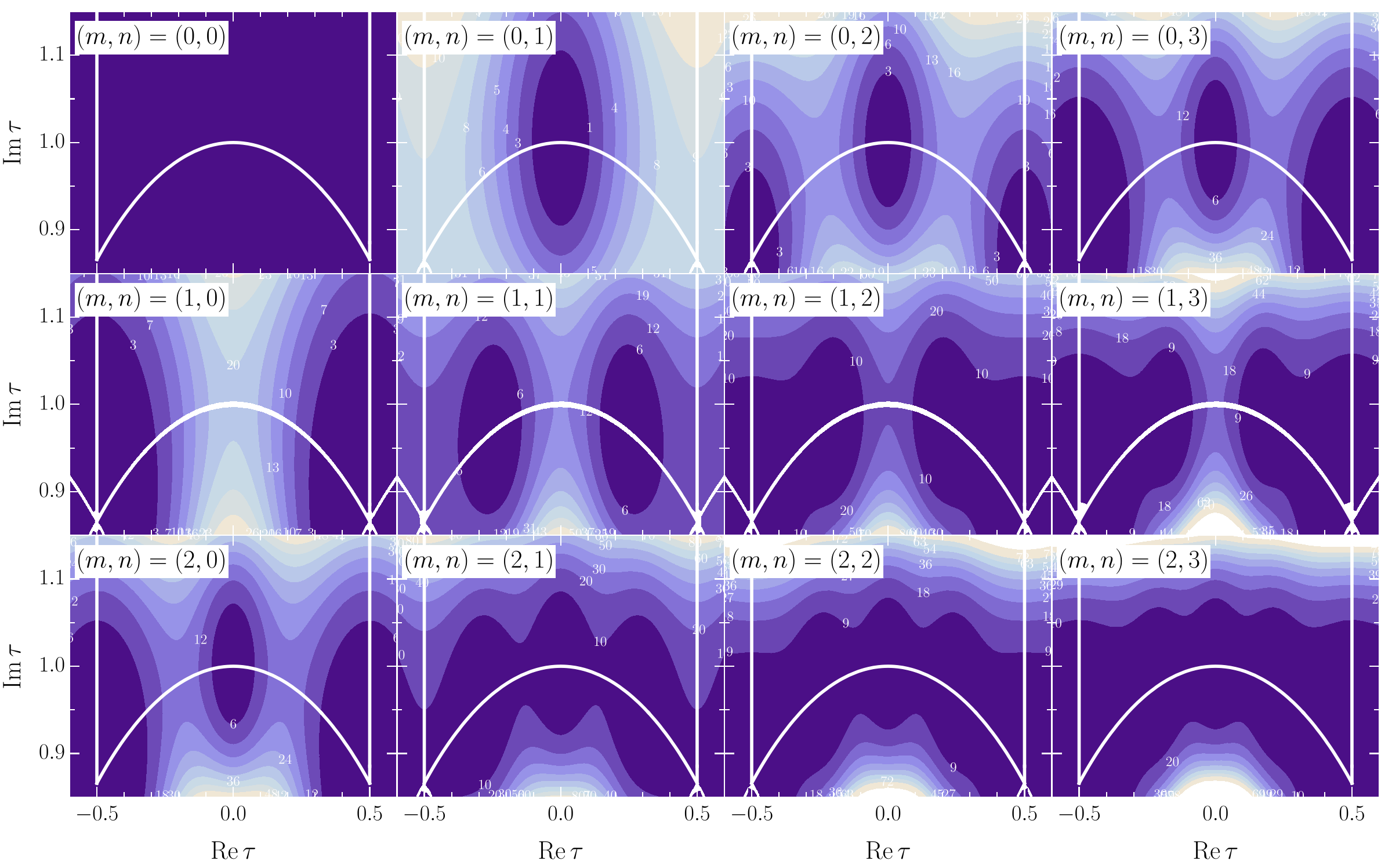}
\caption{Potential $V(\tau,\btau)$ in the global SUSY framework. 
In the case $(m,n)=(0,0)$, the potential $V(\tau,\btau)=0$. 
Numbers on the contours correspond to the values of $V/\Lambda_V^4$.
The white line delimits the fundamental domain of the modular group.}
\label{fig:potential2DSUSY}
\end{figure}

\begin{figure}[t]
\centering
\includegraphics[width=\textwidth]{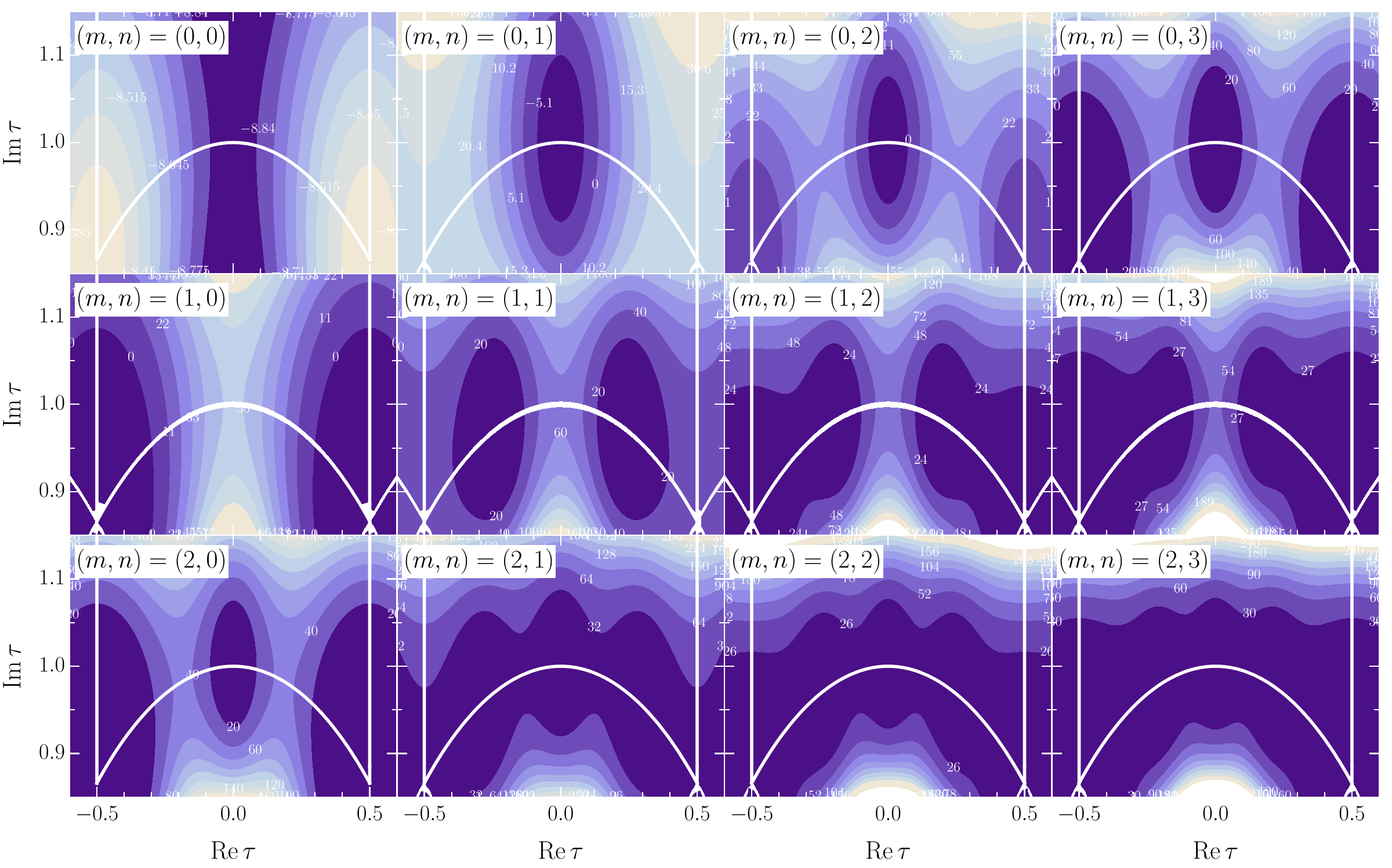}
\caption{Potential $V(\tau,\btau)$ in the supergravity framework. 
Unlike in global SUSY, the potential can be negative. 
Numbers on the contours correspond to the values of $V/\Lambda_V^4$.
The white line delimits the fundamental domain of the modular group.}
\label{fig:potential2DSUGRA}
\end{figure}

In Figs.~\ref{fig:potential2DSUSY} and \ref{fig:potential2DSUGRA}, 
we provide two-dimensional projections of the modular-invariant 
potentials under study in global SUSY and supergravity, respectively.
While these figures capture the overall structure of the potentials, 
they are too ``coarse-grained'' to resolve their global minima. 
In particular, for the supergravity potentials with $(m,0)$, the global AdS minima 
occur inside the fundamental domain, and for $m \geq 1$, they lie 
in the vicinity of $\tau = \omega$~\cite{Novichkov:2022wvg} (see Figs.~2 and 4 therein).

\section{Primordial black hole formation}
\label{app:pbh-evolution}
%
In this appendix, we describe the numerical evolution of the spherical wall used in section~\ref{subsec:PBHs}. We adopt conformal coordinates in the radial--time plane
\begin{equation}
 ds^2=e^{2{U_\mathrm{sph}}(\eta_\mathrm{c},\tilde r)}\left(d\eta_\mathrm{c}^2-d\tilde r^2\right)-R^2(\eta_\mathrm{c},\tilde r)\,d\Omega_2^2\,,
\end{equation}
where $U_\mathrm{sph}$ is the logarithm of the conformal factor in the radial--time part of the spherical metric, $\eta_\mathrm{c}$ is conformal time and $\tilde r$ increases towards the parent universe. Dots and primes in this section denote derivatives with respect to $\eta_\mathrm{c}$ and $\tilde r$, respectively. The normal observers have four-velocity $N=e^{-{U_\mathrm{sph}}}\partial_{\eta_\mathrm{c}}$ and the outward unit radial vector is $s=e^{-{U_\mathrm{sph}}}\partial_{\tilde r}$, so that $dr=e^{U_\mathrm{sph}} d\tilde r$, $\Gamma=e^{-{U_\mathrm{sph}}}R'$ and $\mathcal V=e^{-{U_\mathrm{sph}}}\dot R$. We normalise the initial exterior scale factor to unity and set $\eta_\mathrm{c}=0$ at $t_i$. The time shown in Fig.~\ref{fig:pbh-geometry-throat} is then $t=t_i+\eta_\mathrm{c}+H_i\eta_\mathrm{c}^2/2$, with $H_i=1/(2t_i)$, as measured in the unperturbed exterior.

To simplify the treatment of the modulus potential and the wall profile, we introduce an auxiliary scalar field $\psi$ with a canonically normalised kinetic term and a potential
\begin{align}
 V_\mathrm{reg}(\psi)&=\frac{f^2}{\delta_\mathrm{reg}^2}\left[1-\cos\left(\frac{\psi}{f}\right)\right]\,.
\end{align}
Choosing $f^2=\sigma\delta_\mathrm{reg}/8$ matches the planar wall tension to the tension $\sigma$ of the modular domain wall. The parameter $\delta_\mathrm{reg}$ sets the characteristic thickness of the regularised wall. For the main benchmarks in section~\ref{subsec:PBHs}, we take $\delta_\mathrm{reg}=0.008\,t_\sigma$ to meet the thin-wall condition. 

We denote $E_\mathrm{tot}=T_{\mu\nu}N^\mu N^\nu$, $J_\mathrm{tot}=-T_{\mu\nu}N^\mu s^\nu$, $S_\mathrm{tot}=T_{\mu\nu}s^\mu s^\nu$ and $P_{\perp,\mathrm{tot}}$ as the total energy density, outward momentum density, radial stress and tangential pressure of the fluid and auxiliary field, respectively, and further introduce $w\equiv GM_\mathrm{MS}/R^3$.  The Einstein equations and the field equation then give rise to the following evolution system
\begin{align}
 \ddot R&=R''-2e^{2{U_\mathrm{sph}}}wR+4\pi Ge^{2{U_\mathrm{sph}}}R(E_\mathrm{tot}-S_\mathrm{tot})\,,\\
 \ddot U_\mathrm{sph}&=U''_\mathrm{sph}+2e^{2{U_\mathrm{sph}}}w-4\pi Ge^{2{U_\mathrm{sph}}}(E_\mathrm{tot}-S_\mathrm{tot}+2P_{\perp,\mathrm{tot}})\,,\\
 \dot w&=-(4\pi GS_\mathrm{tot}+3w)\frac{\dot R}{R}-4\pi GJ_\mathrm{tot}\frac{R'}{R}\,,\\
 \ddot\psi&=\psi''+\frac{2R'}{R}\psi'-\frac{2\dot R}{R}\dot\psi-\frac{e^{2{U_\mathrm{sph}}}f}{\delta_\mathrm{reg}^2}\sin\left(\frac{\psi}{f}\right)\,.
\end{align}
For the scalar-radiation system considered here, the total energy-momentum tensor is $T^{\mu\nu}=T_\psi^{\mu\nu}+T_\mathrm{rad}^{\mu\nu}$, where $T_\psi^{\mu\nu}=\partial^\mu\psi\partial^\nu\psi-g^{\mu\nu}[\frac12\partial_\lambda\psi\partial^\lambda\psi-V_\mathrm{reg}(\psi)]$ and $T_\mathrm{rad}^{\mu\nu}=(\rho+p)u^\mu u^\nu-pg^{\mu\nu}$ with $p=\rho/3$ and $u^\mu$ the fluid four-velocity. The above equations should be solved together with $\nabla_\mu T_\mathrm{rad}^{\mu\nu}=0$. The radiation interacts with the wall only through gravity. At finite $\delta_\mathrm{reg}$, the geometry and mass vary continuously across the scalar profile.  Note that the junction conditions in eq.~\eqref{eq:pbh-shell-junction} are recovered in the thin-shell limit.

The wall and radiation are initially at rest relative to the slice. We choose $U_{\mathrm{sph},i}=0$ so that initially $dr=d\tilde r$, and initialise $\psi_i=4f\arctan\exp[(\tilde r-\tilde r_\mathrm{w})/\delta_\mathrm{reg}]$ with $\dot\psi_i=0$. The coordinate $\tilde r_\mathrm{w}$ is adjusted to give $R(\tilde r_\mathrm{w})=R_i=2\sqrt{\beta\chi}\,t_\sigma$. We assume that the wall forms from the radiation background, with its mass compensated by a surrounding radiation deficit. To match the unperturbed exterior, we take this deficit to extend to $R_c=3R_i$ with
\begin{equation}
 \rho_i(R)=\rho_c(t_i)
 \begin{cases}
 1-D(1-R^2/R_c^2)^3\,,&R<R_c\,,\\
 1\,,&R\geq R_c\,,
 \end{cases}
\end{equation}
where the constant $D$ sets the relative amplitude of the radiation deficit.
On the other hand, the initial expansion rate near the wall need not coincide with that of the background. We choose an enhanced interior expansion rate near the wall, $H_T=H_i[1+\kappa F(\xi)]$, with $\xi=(R-R_i)/(R_c-R_i)$, to raise $\Gamma_\mathrm{in}$ and keep $\Gamma_\mathrm{out}>0$ initially. We set $F=1$ for $R\leq R_i$, $F(\xi)=1-10\xi^3+15\xi^4-6\xi^5$ for $R_i<R<R_c$, and $F=0$ for $R\geq R_c$. This is the lowest-degree polynomial interpolating between unity and zero with vanishing first and second derivatives at $R=R_i$ and $R=R_c$, ensuring a smooth connection between the enhanced interior expansion and the background. The momentum constraint fixes the radial rate $H_L=H_T+R\,dH_T/dR$, giving $\dot R=H_TR$ and $\dot U_\mathrm{sph}=H_L$ on the initial slice. The $\eta_{\rm c}\eta_{\rm c}$ component of the Einstein equations on the initial slice is integrated as
\begin{equation}
 \frac{dR}{dr}=\Gamma\,,\qquad
 \frac{d\Gamma}{dr}=\frac{1-\Gamma^2}{2R}+R\left(H_TH_L+\frac{H_T^2}{2}\right)-4\pi GR(\rho_i+\rho_\mathrm{reg})\,,
\end{equation}
with  $R(0)=0$, $\Gamma(0)=1$ and $\rho_\mathrm{reg}=(\psi_i')^2/2+V_\mathrm{reg}(\psi_i)$. We solve for $D$ together with $\tilde r_\mathrm{w}$ so that the exterior mass matches $4\pi\rho_c(t_i)R^3/3$. This compensation profile is distributed over a region larger than the wall core and keeps the radiation density positive.

The choice of initial time and wall radius is restricted by the physical wall thickness and the absence of an initial throat. For $A=13$, we use $\delta_{90}/t_\sigma\simeq0.073$ and impose $\delta_{90}/(2t_i)\lesssim0.15$ as a screening condition for the thin-wall approximation. Together with $R_i\geq2t_i$, this gives $\chi\geq\beta\gtrsim0.24$. The junction condition in eq.~\eqref{eq:pbh-shell-junction} yields $\Gamma_\mathrm{out}=\Gamma_\mathrm{in}-4\sqrt{\beta\chi}$, so $\Gamma_\mathrm{out}>0$ requires $\chi<\Gamma_\mathrm{in}^2/(16\beta)$. An unperturbed, spatially flat FRW interior would have $\Gamma_\mathrm{in}=1$, while $\kappa$ and $D$ introduced above both raise $\Gamma_\mathrm{in}$.

We fix $A=13$, $\beta=0.28$, $\kappa=0.1$ and $\chi=0.28,0.30,0.32$. For $\chi=0.30$, solving the initial constraints in the thin-shell limit gives $D\simeq0.345$, $\Gamma_\mathrm{in}\simeq1.235$ and $\Gamma_\mathrm{out}\simeq0.076$. The finite-width initial conditions approach these values as $\delta_\mathrm{reg}$ decreases. We check that $\rho_i>0$, $\Gamma>0$ and no future-trapped spheres are present initially. For the physical wall, $\delta_{90}/R_i\simeq0.12$--$0.13$ and $\delta_{90}H_T\simeq0.14$ motivate the thin-wall treatment as an approximation. As the wall core becomes increasingly narrow in the conformal coordinate, we continue the evolution in an exterior domain whose inner boundary follows an outgoing radial null curve, and track exterior horizon formation without continuing to resolve the wall core. We initialise this continuation by interpolating the metric, scalar and radiation data from the last resolved spatial slice onto an exterior grid, where we evolve the same coupled equations. For $\chi=0.30$, this extends the calculation beyond the $t=1.02\,t_\sigma$ slice shown in Fig.~\ref{fig:pbh-geometry-throat}.

For the outgoing and ingoing radial lightlike directions $k_\pm=N\pm s$, the fractional rates of change of the light-front sphere area are
\begin{equation}
 \theta_\pm\equiv\frac{1}{4\pi R^2}k_\pm^\mu\partial_\mu(4\pi R^2)=\frac{2e^{-{U_\mathrm{sph}}}}{R}(\dot R\pm R')\,.
\end{equation}
We search the parent-universe region for zeros of $\theta_+$ with $\theta_-<0$, and select the outermost root in $\tilde r$. Repeating this search tracks the outermost black-hole apparent horizon, including any new roots that appear farther out. The Misner--Sharp relation gives the horizon mass as $M_\mathrm{AH}(t)=R_\mathrm{AH}(t)/(2G)$, with $M_\mathrm{AH}^{(0)}$ evaluated at the first detection time $t_\mathrm{AH}$. For $\chi=0.30$, the outer black-hole apparent horizon is first detected at $t\simeq1.08\,t_\sigma$. Even at fixed $\sigma$ and $\chi$, the formation time and horizon mass depend on the initial time $t_i=\beta t_\sigma$, the expansion enhancement $\kappa$ and the radiation compensation profile. The masses quoted in section~\ref{subsec:PBHs} therefore refer to the benchmark initial conditions specified above.

\small
\bibliographystyle{JHEP.bst}
\bibliography{refs.bib}

\end{document}